\documentclass[aps,prd,preprint,titlepage,superscriptaddress,nofootinbib]{revtex4-2}

\usepackage{graphicx}
\usepackage{amsmath}
\usepackage{amsfonts}      
\usepackage{hyperref}     
\usepackage{multirow}
\usepackage{xcolor}
\usepackage{slashed}
\usepackage{makecell}
\allowdisplaybreaks

\newcommand{\nn}{\nonumber\\}

\begin{document}
\title{Rare decays $\Xi_b\to\Xi\ell^+\ell^-,\, \Xi\gamma$ from SCET light-cone sum rules}

\author{Chao Wang}
\email[]{chaowang@nankai.edu.cn}
\affiliation{ \small Faculty of Mathematics and Physics, Huai'an University, Huaian 223001,  China}

\date{\today}

\begin{abstract}
	We study $\Xi_b\to\Xi\ell^+\ell^-$ and $\Xi_b\to\Xi\gamma$ at large recoil using light-cone sum rules in soft-collinear effective theory, including the complete leading-power contributions up to $\mathcal{O}(\alpha_s)$. At maximum recoil, we obtain the soft form factor $\xi_\Xi^{\mathrm{NLO}}(0)=0.248^{+0.097}_{-0.085}$, where the $\Xi_b$ distribution-amplitude parameter $\omega_0$ dominates the uncertainty. Including the nonlocal contributions, we calculate the differential branching fractions, lepton forward-backward asymmetry, and dilepton longitudinal polarization fraction for $\Xi_b\to\Xi\ell^+\ell^-$. The zero crossing of the forward-backward asymmetry is predicted as $q_0^2 = 3.46^{+0.08}_{-0.05}~\mathrm{GeV}^2$ for $\Xi_b^-$ and $3.41^{+0.09}_{-0.06}~\mathrm{GeV}^2$ for $\Xi_b^0$, with the splitting driven by spectator photon emission. For the radiative channels, we predict the branching fractions $\mathcal{B}(\Xi_b^-\to\Xi^-\gamma)=(2.97^{+2.63}_{-1.81})\times10^{-5}$ and $\mathcal{B}(\Xi_b^0\to\Xi^0\gamma)=(2.94^{+2.60}_{-1.79})\times10^{-5}$.
\end{abstract}

\maketitle


\section{Introduction}
\label{sec:intro}

The rare decays $\Xi_b\to\Xi\ell^+\ell^-$ and $\Xi_b\to\Xi\gamma$ are driven by $b\to s$ flavor-changing neutral currents~\cite{Blake:2016review} and offer an independent baryonic check of the low-$q^2$ rate tensions seen in meson channels such as $B_s^0\to\phi\mu^+\mu^-$~\cite{LHCb:2021phimumu}. Since the narrow $\Xi$ baryon decays weakly via $\Xi\to\Lambda\pi$, these modes avoid the resonance-width systematics of $B\to K^*\ell^+\ell^-$ and allow measurements of polarization and angular observables sensitive to right-handed currents~\cite{Hiller:2001zj,Boer:2014kda}. Comparing $\Xi_b\to\Xi$ with $\Lambda_b\to\Lambda$ tests $SU(3)_F$ breaking in heavy-to-light baryon transitions. The spectator photon-emission amplitudes for $\Xi_b^-(bsd)$ and $\Xi_b^0(bsu)$ differ even in the isospin limit of the local form factors.

On the experimental side, LHCb set the limit $\mathcal B(\Xi_b^-\to\Xi^-\gamma)<1.3\times10^{-4}$ at $95\%$ confidence level (C.L.)~\cite{LHCb:2021hfz} and subsequently observed $\Xi_b^-\to\Xi^-\mu^+\mu^-$~\cite{LHCb:2026ymd}, placing a $90\%$ C.L. upper limit of $4.7\times10^{-8}~\mathrm{GeV}^{-2}$ on the bin-averaged differential branching fraction in $[0.1,8.0]~\mathrm{GeV}^2$. On the theoretical side, predictions for these decays have been obtained using QCD light-cone sum rules (LCSR)~\cite{Khodjamirian:2023wol} with $\Xi$~\cite{Azizi:2011mw,Liu:2011em,Olamaei:2021eyo} or $\Xi_b$~\cite{Aliev:2023mdf} light-cone distribution amplitudes (LCDAs), $SU(3)_F$ symmetry~\cite{Wang:2020wxn,Wang:2021uzi}, quark models~\cite{Geng:2022xpn,Davydov:2022glx}, and perturbative QCD~\cite{Rui:2025ajk}. Lattice QCD (LQCD) calculations now provide  determinations of all ten local $\Xi_b\to\Xi$ form factors at high $q^2$~\cite{Farrell:2026swf}. Because the low-$q^2$ region relies on $z$-expansion extrapolations with larger uncertainties and requires a separate treatment of nonfactorizable spectator effects, a direct QCD calculation at large recoil provides a valuable complement.

At large recoil, hard-scattering amplitudes in soft-collinear effective theory (SCET)~\cite{Bauer:2000yr,Beneke:2002ph} begin at $\mathcal{O}(\alpha_s^2)$, whereas at physical $b$-quark masses the soft-overlap mechanism dominates and reduces the ten QCD form factors to a single soft form factor $\xi_\Xi$~\cite{Feldmann:2011xf,Mannel:2011xg}. Because a single hard-collinear exchange  leaves one spectator quark soft, complete factorization into baryon LCDAs fails. Instead, SCET light-cone sum rules with heavy-hadron LCDAs~\cite{Khodjamirian:2005ea,DeFazio:2007hw} can treat both local and nonlocal matrix elements, and have been developed for $\Lambda_b\to\Lambda$ from leading order (LO) to next-to-leading order (NLO), including nonfactorizable spectator contributions~\cite{Feldmann:2011xf,Wang:2015ndk,Feldmann:2023plv,Lu:2025gjt}. In this work, we extend this framework to $\Xi_b\to\Xi\ell^+\ell^-$ and $\Xi_b\to\Xi\gamma$. We derive the NLO sum rule for $\xi_\Xi$ while retaining terms linear in the transverse spectator momenta in the one-loop matching. Hard logarithms are resummed to next-to-leading-logarithmic (NLL) accuracy, and the B- and C-type contributions are evaluated at their first nonvanishing orders. We then examine how spectator photon emission affects the forward-backward asymmetry in $\Xi_b\to\Xi\ell^+\ell^-$ and the branching fractions of the two radiative modes.

The outline of this article is as follows. Section~\ref{sec:framework} presents the factorization formulas and defines the decay observables. In Sec.~\ref{sec:lcsr} we derive the LCSR for the A-, B-, and C-type form factors and verify the one-loop factorization-scale independence of the A-type contribution. We discuss the numerical inputs, sum-rule stability, and phenomenological predictions in Sec.~\ref{sec:numerical} and conclude in Sec.~\ref{sec:conclusion}. Appendix~\ref{appendix-A} collects the $\Xi_b$ LCDAs, generalized soft functions, and one-loop evolution equations.

\section{Factorization framework and decay observables}
\label{sec:framework}

The effective weak Hamiltonian governing $b \to s$ transitions is
\begin{align}
	\mathcal{H}_{\mathrm{eff}} = -\frac{G_F}{\sqrt{2}}\,V_{tb}V_{ts}^* \sum_{i=1}^{10} C_i(\mu)\,\mathcal{O}_i(\mu)\,,
\end{align}
where we adopt the standard operator basis of Refs.~\cite{Chetyrkin:1996vx,Beneke:2001at} and neglect doubly Cabibbo-suppressed terms proportional to $V_{ub}V_{us}^*$. In the $\Xi_b$ rest frame ($v^\mu = (n^\mu + \bar{n}^\mu)/2$ with $n^2 = \bar{n}^2 = 0$, $n\cdot\bar{n} = 2$), the energetic $\Xi$ baryon moves near the $\bar{n}$ direction with large light-cone momentum $n\cdot p \simeq 2E_\Xi \simeq M_{\Xi_b} - q^2/M_{\Xi_b}$ for $q^2 \ll M_{\Xi_b}^2$. Matching $\mathcal{H}_{\mathrm{eff}}$ onto SCET at the hard scale $\mu_h \sim m_b$ yields three classes of effective operators: the leading A-type and subleading B-type operators for $b \to s\ell^+\ell^-$~\cite{Beneke:2004rc,Ali:2006ew},
\begin{align}
	Q_{1(3)}^{A}(s) &= \bar{\xi}_s(sn)(1+\gamma_5)\gamma_{\perp}^{\mu} h_v(0)\, \bar{\ell}\gamma_\mu(\gamma_\mu\gamma_5)\ell \,, \nn
	Q_{2(4)}^{A}(s) &= \bar{\xi}_s(sn)(1+\gamma_5)\frac{\bar{n}^{\mu}}{\bar{n}\cdot v} h_v(0)\, \bar{\ell}\gamma_\mu(\gamma_\mu\gamma_5)\ell \,, \nn
	Q_{1(3)}^{B}(s,r) &= \bar{\xi}_s(sn)(1+\gamma_5)\gamma_{\perp}^{\mu} \slashed{\mathcal{A}}_{hc\perp}(rn) h_v(0)\, \bar{\ell}\gamma_\mu(\gamma_\mu\gamma_5)\ell \,, \nn
	Q_{2(4)}^{B}(s,r) &= \bar{\xi}_s(sn)(1+\gamma_5) \slashed{\mathcal{A}}_{hc\perp}(rn) \frac{\bar{n}^{\mu}}{\bar{n}\cdot v} h_v(0)\, \bar{\ell}\gamma_\mu(\gamma_\mu\gamma_5)\ell \,,
\end{align}
their radiative counterparts for $b \to s\gamma$~\cite{Becher:2005fg},
\begin{align}
	Q_{\gamma}^{A}(s,t) &= \bar{\xi}_s(sn)(1+\gamma_5) \slashed{A}_{hc\perp}^{\mathrm{(em)}}(t\bar{n}) h_v(0) \,, \nn
	Q_{\gamma,1}^{B}(s,r,t) &= \bar{\xi}_s(sn)(1+\gamma_5) \slashed{A}_{hc\perp}^{\mathrm{(em)}}(t\bar{n}) \slashed{\mathcal{A}}_{hc\perp}(rn) h_v(0) \,, \nn
	Q_{\gamma,2}^{B}(s,r,t) &= \bar{\xi}_s(sn)(1+\gamma_5) \slashed{\mathcal{A}}_{hc\perp}(rn) \slashed{A}_{hc\perp}^{\mathrm{(em)}}(t\bar{n}) h_v(0) \,,
\end{align}
and the nonfactorizable four-quark C-type operators involving a spectator quark $q$ ($q = d, s$ for $\Xi_b^-$ and $q = u, s$ for $\Xi_b^0$)~\cite{Lu:2025gjt},
\begin{align}
	Q_{1,3}^{C}(s,r,t) &= \bar{\xi}_s(sn)(1+\gamma_5)\gamma_{\perp}^{\mu} h_v(0)\, \bar{\xi}_q(rn)\gamma_{\mu}^{\perp}(1\mp\gamma_5)\chi_q(t\bar{n}) \,, \nn
	Q_{2,4}^{C}(s,r,t) &= \bar{\xi}_s^i(sn)(1+\gamma_5)\gamma_{\perp}^{\mu} h_v^j(0)\, \bar{\xi}_q^j(rn)\gamma_{\mu}^{\perp}(1\mp\gamma_5)\chi_q^i(t\bar{n}) \,,
	\label{eq:QC}
\end{align}
where $\xi_s$ ($\chi_q$) is the gauge-invariant hard-collinear (anti-hard-collinear) quark field, $h_v$ is the effective heavy-quark field, $\mathcal{A}_{hc\perp}^\nu = g_s A_{hc\perp}^\nu$, and $A_{hc\perp}^{\mathrm{(em)}}$ is the photon field.

The hadronic matrix elements of the A-, B-, and C-type operators are parametrized by one local soft form factor $\xi_\Xi(n\cdot p)$ and momentum-fraction-dependent form factors $\Delta\xi_\Xi^B(u, n\cdot p)$ and $\Delta_i\xi_\Xi^C(u, n\cdot p)$:
\begin{align}
	&\langle \Xi(p, s') | O_i^A | \Xi_b(v, s) \rangle
	= \xi_\Xi(n\cdot p)\,\bar{u}_\Xi(p, s') \Gamma_i^A u_{\Xi_b}(v, s)\,, \nonumber\\[4pt]
	&n\cdot p \int \frac{da}{2\pi}\, e^{-iu\,n\cdot p\,a}\,
	\langle \Xi(p, s') | O_j^B(a) | \Xi_b(v, s) \rangle \nn
	&\quad = M_{\Xi_b}\,\Delta\xi_\Xi^B(u, n\cdot p)\,\bar{u}_\Xi(p, s') \gamma_\perp^\nu \Gamma_{j,\nu}^B u_{\Xi_b}(v, s)\,, \nonumber\\[4pt]
	&n\cdot p \int \frac{da}{2\pi}\, e^{-iu\,n\cdot p\,a}\,
	\langle \Xi(p, s')\gamma^{(*)}(q, \lambda) | Q_i^C(0, a, 0) | \Xi_b(v, s) \rangle \nn
	&\quad = g_{\mathrm{em}} M_{\Xi_b}^2 \epsilon_\nu^*(q, \lambda)\,\Delta_i\xi_\Xi^C(u, n\cdot p)\,
	\bar{u}_\Xi(p, s')(1+\gamma_5)\gamma_\perp^\nu u_{\Xi_b}(v, s)\,,
	\label{eq:def-xi}
\end{align}
where $O_i^A(0)=\bar{\xi}_s(0)\Gamma_i^A h_v(0)$,  $O_j^B(a) = \bar{\xi}_s(0)\Gamma_{j,\nu}^B \mathcal{A}_{hc\perp}^\nu(an) h_v(0)$, and the Dirac structures are
\begin{align}
	\Gamma_{1,3}^A &= \Gamma_\gamma^A = (1+\gamma_5)\gamma_\perp^\mu\,, \quad
	\Gamma_{2,4}^A = (1+\gamma_5)\frac{\bar{n}^\mu}{\bar{n}\cdot v}\,, \nn
	\Gamma_{1,3,\nu}^B &= \Gamma_{\gamma,1,\nu}^B = (1+\gamma_5)\gamma_\perp^\mu\gamma_{\nu}\,, \quad
	\Gamma_{2,4,\nu}^B = (1+\gamma_5)\gamma_{\nu}\frac{\bar{n}^\mu}{\bar{n}\cdot v}\,, \quad
	\Gamma_{\gamma,2,\nu}^B = (1+\gamma_5)\gamma_{\nu}\gamma_\perp^\mu\,.
\end{align}
In four dimensions, $Q_{1,3}^B$ and $Q_{\gamma,1}^B$ do not contribute at LO, while $Q_{2,4}^B$ and $Q_{\gamma,2}^B$ survive.
Combining Eq.~\eqref{eq:def-xi} with the hard matching coefficients~\cite{Beneke:2004rc,Ali:2006ew,Becher:2005fg,Lu:2025gjt} yields the factorized decay amplitudes for $\Xi_b \to \Xi \ell^+ \ell^-$ and $\Xi_b \to \Xi \gamma$,
\begin{align}
	\mathcal{M}(s,s',s_1,s_2)
	&= -\sum_{i=1}^{4} \tilde{C}_i^A(n\cdot p, \mu)\,\xi_\Xi(n\cdot p, \mu)\,
	\bar{u}_\Xi(p, s')\Gamma_i^A u_{\Xi_b}(v, s)\,
	\bar{u}(p_1, s_1)\Gamma_i^{\ell\ell} v(p_2, s_2) \nn
	&\quad - M_{\Xi_b}\sum_{i=2,4}\int_0^1 du\, C_i^B(n\cdot p, \bar{u})\,\Delta\xi_\Xi^B(u, n\cdot p) \nn
	&\qquad \times \bar{u}_\Xi(p, s')\,2(1-\gamma_5)\frac{\bar{n}^\mu}{\bar{n}\cdot v} u_{\Xi_b}(v, s)\,
	\bar{u}(p_1, s_1)\Gamma_i^{\ell\ell} v(p_2, s_2)\,,\nn
\mathcal{M}(s, s', \lambda)
&= -\epsilon_\mu^*(q, \lambda)\,\biggl\{
\tilde{C}_\gamma^A(\mu)\,\xi_\Xi(M_{\Xi_b}, \mu)\,\bar{u}_\Xi(p, s')(1+\gamma_5)\gamma_\perp^\mu u_{\Xi_b}(v, s) \nn
&\quad + M_{\Xi_b}\int_0^1 du\, C_{\gamma,2}^B(\bar{u})\,\Delta\xi_\Xi^B(u, M_{\Xi_b})\,
\bar{u}_\Xi(p, s')\,2(1-\gamma_5)\gamma_\perp^\mu u_{\Xi_b}(v, s)
\biggr\}\,,
	\label{eq:amp}
\end{align}
where $n\cdot p = M_{\Xi_b}$ for the on-shell radiative decay ($q^2 = 0$), $\bar{u} = 1 - u$, $\Gamma_{1,2}^{\ell\ell} = \gamma_\mu$, and $\Gamma_{3,4}^{\ell\ell} = \gamma_\mu\gamma_5$. We absorb the C-type contributions into $\tilde{C}_{1,\gamma}^A = C_{1,\gamma}^A + \Delta C_{1,\gamma}^A$ with
\begin{align}
	\Delta C_1^A(q^2) &= -4\pi\alpha_{\mathrm{em}}\,\frac{M_{\Xi_b}^2}{q^2}\sum_{i=1}^{4}\int_0^1 du\,C_i^C(n\cdot p, \bar{u})\,\frac{\Delta_i\xi_\Xi^C(u, n\cdot p)}{\xi_\Xi(n\cdot p)}\,, \nn
	\Delta C_\gamma^A &= g_{\mathrm{em}} M_{\Xi_b}^2 \sum_{i=1}^{4}\int_0^1 du\,C_i^C(M_{\Xi_b}, \bar{u})\,\frac{\Delta_i\xi_\Xi^C(u, M_{\Xi_b})}{\xi_\Xi(M_{\Xi_b})}\,,
\end{align}
and set $\tilde{C}_{2,3,4}^A = C_{2,3,4}^A$. Perturbative charm loops are included in the hard coefficients, with nonlocal soft-gluon charm-loop effects neglected. To resum large logarithms between the hard scale $\mu_h$ and the hard-collinear scale $\mu$, the leading A-type matching coefficients are evolved at NLL accuracy via
\begin{align}
	C_i^A(n\cdot p, \mu) = U_A(n\cdot p, \mu_h, \mu)\,C_i^A(n\cdot p, \mu_h)\,, \quad
	C_\gamma^A(\mu) = U_A(M_{\Xi_b}, \mu_h, \mu)\,C_\gamma^A(\mu_h)\,,
\end{align}
where the evolution factor takes the standard form~\cite{Hill:2004if}
\begin{align}
	U_A(n\cdot p, \mu_h, \mu) = \left(\frac{n\cdot p}{\mu_h}\right)^{a(\mu_h, \mu)}
	\exp\!\left[S(\mu_h, \mu) + \frac{5 C_F}{2\beta_0}\ln\frac{\alpha_s(\mu)}{\alpha_s(\mu_h)}\right]\,,
\end{align}
with the explicit NLL expressions for $S(\mu_h,\mu)$ and $a(\mu_h,\mu)$ given in~\cite{Bosch:2003fc}.

From Eq.~\eqref{eq:amp}, neglecting the light lepton mass ($q^2 \gg 4m_\ell^2$), the double-differential decay width for $\Xi_b \to \Xi \ell^+ \ell^-$ reads
\begin{align}
	\frac{d^2\Gamma(\Xi_b \to \Xi \ell^+ \ell^-)}{dq^2\,d\cos\theta}
	= \mathcal{N}\Bigl[F_T(q^2)(1 + \cos^2\theta) + 2 F_A(q^2)\cos\theta + 2 F_L(q^2)(1 - \cos^2\theta)\Bigr]\,,
	\label{eq:d2Gamma}
\end{align}
where $\mathcal{N} = 1/(256\,M_{\Xi_b}^3\pi^3)$, and $\theta$ is the angle between $\ell^-$ and the $\Xi$ baryon in the dilepton rest frame. The angular structure functions are
\begin{align}
	F_T(q^2) &= \lambda(s_+ + s_-)\,q^2\bigl(|A_1|^2 + |A_3|^2\bigr)\,, \quad
	F_A(q^2) = 4\lambda^2 q^2\,\operatorname{Re}\bigl(A_1^* A_3\bigr)\,, \nn
	F_L(q^2) &= \frac{1}{2}\lambda\,|n(q^2)|^2\Bigl[
	s_+\bigl(|A_2 + B_2|^2 + |A_4 + B_4|^2\bigr)
	+ s_-\bigl(|A_2 - B_2|^2 + |A_4 - B_4|^2\bigr)
	\Bigr]\,,
\end{align}
with the kinematic functions defined as 
\begin{align}
	s_{\pm}=(M_{\Xi_b}\pm m_\Xi)^2-q^2\,, \quad \lambda=\sqrt{s_+s_-} \,, \quad n(q^2)=\frac{M_{\Xi_b}^2-m_\Xi^2+q^2+\lambda }{2M_{\Xi_b}}\,,
\end{align}
and the effective helicity amplitudes
\begin{align}
	A_i(q^2) \equiv \tilde{C}_i^A(n\cdot p, \mu)\,\xi_\Xi(n\cdot p, \mu)\,, \quad
	B_i(q^2) \equiv 2 M_{\Xi_b}\int_0^1 du\, C_i^B(n\cdot p, \bar{u})\,\Delta\xi_\Xi^B(u, n\cdot p)\,.
\end{align}

Integrating Eq.~\eqref{eq:d2Gamma} over $\cos\theta$, we define the differential branching fraction $d\mathcal{B}/dq^2$, leptonic forward-backward asymmetry $A_{\mathrm{FB}}(q^2)$, and dilepton longitudinal polarization fraction $f_L(q^2)$ as
\begin{align}
	\frac{d\mathcal{B}}{dq^2} &= \tau_{\Xi_b}\frac{d\Gamma}{dq^2}
	= \frac{8}{3}\,\tau_{\Xi_b}\,\mathcal{N}\bigl[F_T(q^2) + F_L(q^2)\bigr]\,, \quad f_L(q^2) = \frac{F_L(q^2)}{F_T(q^2) + F_L(q^2)}\,,\nn
	A_{\mathrm{FB}}(q^2)
	&= \frac{1}{d\Gamma/dq^2}\left[\int_{-1}^{0} d\cos\theta\,\frac{d^2\Gamma}{dq^2\,d\cos\theta}
	- \int_{0}^{1} d\cos\theta\,\frac{d^2\Gamma}{dq^2\,d\cos\theta}\right] \nn
	&= -\frac{3}{4}\,\frac{F_A(q^2)}{F_T(q^2) + F_L(q^2)}\,.
\end{align}
The corresponding binned observables over an interval $[t_1, t_2]$ are
\begin{align}
	\langle d\mathcal{B}/dq^2 \rangle_{[t_1, t_2]} &= \frac{1}{t_2 - t_1}\int_{t_1}^{t_2} dq^2\,\frac{d\mathcal{B}}{dq^2}\,, \quad
	\langle A_{\mathrm{FB}} \rangle_{[t_1, t_2]}
	= -\frac{3}{4}\,\frac{\int_{t_1}^{t_2} dq^2\,F_A(q^2)}{\int_{t_1}^{t_2} dq^2\,\bigl[F_T(q^2) + F_L(q^2)\bigr]}\,, \nn
	\langle f_L \rangle_{[t_1, t_2]}
	&= \frac{\int_{t_1}^{t_2} dq^2\,F_L(q^2)}{\int_{t_1}^{t_2} dq^2\,\bigl[F_T(q^2) + F_L(q^2)\bigr]}\,.
	\label{eq:binned-obs}
\end{align}
The zero-crossing point $q_0^2$, defined by $A_{\mathrm{FB}}(q_0^2) = 0$, provides a clean probe of $C_7^{\mathrm{eff}}/C_9^{\mathrm{eff}}$ and possible new physics~\cite{Beneke:2001at}.  
For $\Xi_b \to \Xi \gamma$, defining
\begin{align}
	A_\gamma \equiv \tilde{C}_\gamma^A(\mu)\,\xi_\Xi(M_{\Xi_b}, \mu)\,, \quad
	B_\gamma \equiv 2 M_{\Xi_b}\int_0^1 du\, C_{\gamma,2}^B(\bar{u})\,\Delta\xi_\Xi^B(u, M_{\Xi_b})\,,
\end{align}
the radiative branching fraction from Eq.~\eqref{eq:amp} takes the form
\begin{align}
	\mathcal{B}(\Xi_b \to \Xi \gamma)
	&= \frac{\tau_{\Xi_b}}{4\pi M_{\Xi_b}^3}(M_{\Xi_b}^2 - m_\Xi^2)
	\Bigl[(M_{\Xi_b}^2 + m_\Xi^2)  \nn
	&\quad\times  \bigl(|A_\gamma|^2 + |B_\gamma|^2\bigr) 
	- 4 M_{\Xi_b} m_\Xi \operatorname{Re}\bigl(A_\gamma^* B_\gamma\bigr)\Bigr]\,.
	\label{eq:BrGam}
\end{align}

\section{SCET light-cone sum rules for $\Xi_b\to\Xi$ form factors}
\label{sec:lcsr}

To construct LCSR for the $\Xi_b \to \Xi$ SCET form factors, we choose the Ioffe-type interpolating current~\cite{Ioffe:1981kw,Belyaev:1982cd} for the $\Xi^-$ baryon (with the $\Xi^0$ case obtained by $d \to u$),
\begin{align}
	J_{\Xi}(x) &= 2\epsilon_{ijk}\Bigl[\bigl(s^{T,i}(x) C d^j(x)\bigr)\gamma_5 s^k(x) - \bigl(s^{T,i}(x) C\gamma_5 d^j(x)\bigr) s^k(x)\Bigr]\nn
	 &\equiv 2\epsilon_{ijk}\,s^{T,i}(x) C (1,\gamma_5)d^j(x)(\gamma_5,1) s^k(x) \,,
\end{align}
where the shorthand $(1,\gamma_5)\cdots(\gamma_5,1)$ denotes the difference of the two Dirac structures in the first line. The coupling of $J_\Xi$ to the ground-state $\Xi$ baryon is parametrized by
\begin{align}
	\langle 0 | J_\Xi(0) | \Xi(p, s') \rangle = \lambda_\Xi(\nu)\,u_\Xi(p, s')\,,
	\label{eq:lambdaXi-def}
\end{align}
where $\nu$ is the $\overline{\mathrm{MS}}$ renormalization scale of the three-quark current.

For the operator product expansion (OPE), the interpolating momentum is assigned hard-collinear scaling $p^\mu = (n\cdot p, \bar{n}\cdot p, p_\perp) \sim (1, \lambda^2, \lambda)\,m_b$, with the parameter $\lambda = \sqrt{\Lambda_{\mathrm{QCD}}/m_b}$. Upon expanding each light-quark field into hard-collinear ($\xi_f \sim \lambda$), small collinear ($\eta_f \sim \lambda^2$), and soft ($q_f \sim \lambda^3$) components ($f = d, s$), the current decomposes in powers of $\lambda$ as
\begin{align}
	J_{\Xi} = J_{\Xi}^{(2)} + J_{\Xi}^{(3)} + J_{\Xi}^{(4)} + \cdots\,,
\end{align}
where terms without soft quarks do not contribute. The relevant components read
\begin{align}
	J_{\Xi}^{(2)} &= 2\epsilon_{ijk}\Bigl[
	q_s^{T,i} C(1,\gamma_5)\xi_d^j\,(\gamma_5,1)\xi_s^k
	+ \xi_s^{T,i} C(1,\gamma_5) q_d^j\,(\gamma_5,1)\xi_s^k\Bigr]\,, \nn
	J_{\Xi}^{(3)} &= 2\epsilon_{ijk}\Bigl[
	q_s^{T,i} C(1,\gamma_5)\eta_d^j\,(\gamma_5,1)\xi_s^k
	+ q_s^{T,i} C(1,\gamma_5)\xi_d^j\,(\gamma_5,1)\eta_s^k
	+ \eta_s^{T,i} C(1,\gamma_5) q_d^j\,(\gamma_5,1)\xi_s^k \nn
	&\qquad\quad + \xi_s^{T,i} C(1,\gamma_5) q_d^j\,(\gamma_5,1)\eta_s^k
	+ \eta_s^{T,i} C(1,\gamma_5)\xi_d^j\,(\gamma_5,1) q_s^k
	+ \xi_s^{T,i} C(1,\gamma_5)\eta_d^j\,(\gamma_5,1) q_s^k\Bigr]\,, \nn
	J_{\Xi}^{(4)} &= 2\epsilon_{ijk}\Bigl[
	q_s^{T,i} C(1,\gamma_5) q_d^j\,(\gamma_5,1)\xi_s^k
	+ \xi_s^{T,i} C(1,\gamma_5) q_d^j\,(\gamma_5,1) q_s^k\Bigr]\,.
\end{align}

\subsection{Factorization of the A-type correlation function}
\label{subsec:lcsr-A}

We start from the vacuum-to-$\Xi_b$ correlation function
\begin{align}
	\Pi_A(\bar n\cdot p) = i\int d^4x\,e^{ip\cdot x}
	\langle 0|T\{J_\Xi(x),O_i^A(0)\}|\Xi_b(v,s)\rangle\,,
	\label{eq:PiA-def}
\end{align}
which is evaluated at fixed $n\cdot p$ in the spacelike region $\bar{n}\cdot p < 0$. The hard-collinear factorization of the correlation function takes the convolutional form
\begin{align}
	\Pi_A(\bar{n}\cdot p) &= \sum_{X} \int_0^\infty d\omega_1 \int_0^\infty d\omega_2 \, J_{X}(\omega_1, \omega_2, \bar{n}\cdot p)\,\langle 0 | \mathcal{O}_{X}(\omega_1, \omega_2) | \Xi_b(v,s) \rangle \nn
	&\equiv \sum_X J_X \otimes \langle \mathcal{O}_X \rangle\,,
	\label{eq:A-factorization}
\end{align}
where $\omega_1$ and $\omega_2$ are the spectator light-cone momenta (with total momentum $\omega = \omega_1 + \omega_2$). To extract the jet functions $J_X$, we replace $|\Xi_b(v,s)\rangle$ in Eq.~\eqref{eq:PiA-def} with the on-shell partonic state $|q_d(k_1)q_s(k_2)h_v\rangle$ and evaluate the resulting partonic amplitude $F_A(\bar{n}\cdot p)$. The corresponding tree-level partonic matrix elements of $\mathcal{O}_X$ are denoted by $\langle\mathcal{O}_X\rangle^{(0)}$.

\subsubsection{Tree-level factorization}

\begin{figure}[tbp]
	\centering
	\includegraphics[width=0.42\textwidth]{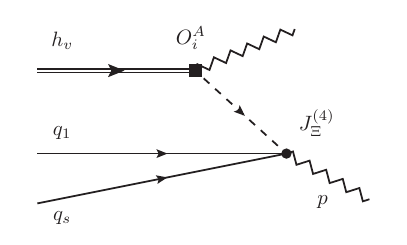}
	\caption{Tree-level diagram for $\Pi_A(\bar{n}\cdot p)$ with $q_1 = d$ ($u$) for $\Xi_b^-$ ($\Xi_b^0$).}
	\label{fig:feyn-A-tree}
\end{figure}
Contracting the hard-collinear $\xi_s$ field in $J_\Xi^{(4)}$ with $O_i^A$, as displayed in Fig.~\ref{fig:feyn-A-tree}, defines the four tree-level operators
\begin{align}
	\mathcal O_1^{(-)}
	&=\int_\tau\epsilon_{abc}
	\left[q_d^{T,a}C(1,\gamma_5)\frac{\slashed{\bar n}\slashed n}{4}q_s^b\right]
	(\gamma_5,1)\frac{\slashed{\bar n}}{2}\Gamma_i^A h_v^c\,,\nn
	\mathcal O_1^{(+)}
	&=\int_\tau\epsilon_{abc}
	\left[q_d^{T,a}C(1,\gamma_5)\frac{\slashed n\slashed{\bar n}}{4}q_s^b\right]
	(\gamma_5,1)\frac{\slashed{\bar n}}{2}\Gamma_i^A h_v^c\,,\nn
	\mathcal O_2^{(-)}
	&=\int_\tau\epsilon_{abc}
	\left[q_d^{T,a}C(1,\gamma_5)\frac{\slashed{\bar n}}{2}\Gamma_i^A h_v^c\right]
	(\gamma_5,1)\frac{\slashed{\bar n}\slashed n}{4}q_s^b\,,\nn
	\mathcal O_2^{(+)}
	&=\int_\tau\epsilon_{abc}
	\left[q_d^{T,a}C(1,\gamma_5)\frac{\slashed{\bar n}}{2}\Gamma_i^A h_v^c\right]
	(\gamma_5,1)\frac{\slashed n\slashed{\bar n}}{4}q_s^b\,,
	\label{eq:A-operators}
\end{align}
where $\int_\tau\equiv\int\frac{d\tau_1\,d\tau_2}{(2\pi)^2}\,e^{i(\omega_1\tau_1+\omega_2\tau_2)}$, with the soft fields $q_d(\tau_1\bar n)$, $q_s(\tau_2\bar n)$, and $h_v(0)$ understood (soft Wilson lines suppressed). 
Since the tree-level partonic matrix elements carry $\delta(\omega_1-\bar n\cdot k_1)\delta(\omega_2-\bar n\cdot k_2)$, matching $F_A^{(0)}$ onto Eq.~\eqref{eq:A-operators} immediately yields the tree-level jet functions
\begin{align}
	J_1^{(-,0)}=J_1^{(+,0)}=-J^{(0)}\,,\quad
	J_2^{(-,0)}=J_2^{(+,0)}=J^{(0)}\,,\quad
	J^{(0)}\equiv\frac{2}{\omega-\bar n\cdot p}\,.
	\label{eq:A-tree-jets}
\end{align}
Applying the $\Xi_b$ LCDA projectors in Eqs.~\eqref{eq:M1-proj} and~\eqref{eq:M2-proj} gives the hadronic matrix elements
\begin{align}
	\langle\mathcal O_1^{(-)}\rangle
	&=-\frac{f_{\Xi_b}^{(1)}}{4}\phi_3^{+-}\,\frac{\slashed{\bar n}}{2}\Gamma_i^A u_{\Xi_b}(v,s)\,,\quad
	\langle\mathcal O_1^{(+)}\rangle
	=-\frac{f_{\Xi_b}^{(1)}}{4}\phi_3^{-+}\,\frac{\slashed{\bar n}}{2}\Gamma_i^A u_{\Xi_b}(v,s)\,,\nn
	\langle\mathcal O_2^{(+)}\rangle
	&=\frac{f_{\Xi_b}^{(2)}}{2}\phi_2\,\frac{\slashed n\slashed{\bar n}}{4}\Gamma_i^A u_{\Xi_b}(v,s)\,,\qquad
	\langle\mathcal O_2^{(-)}\rangle=0\,.
	\label{eq:A-tree-projections}
\end{align}
Inserting Eqs.~\eqref{eq:A-tree-jets} and~\eqref{eq:A-tree-projections} into Eq.~\eqref{eq:A-factorization}, we obtain the tree-level correlation function
\begin{align}
	\Pi_A^{(0)}(\bar n\cdot p)
	=\int_0^\infty\frac{d\omega}{\omega-\bar n\cdot p}
	\bigg[\frac{f_{\Xi_b}^{(1)}}{2}
	\big(\tilde\phi_3^{+-}(\omega)+\tilde\phi_3^{-+}(\omega)\big)
	\frac{\slashed{\bar n}}{2}+f_{\Xi_b}^{(2)}\tilde\phi_2(\omega)
	\frac{\slashed n\slashed{\bar n}}{4}\bigg]\Gamma_i^A u_{\Xi_b}(v,s)\,,
	\label{eq:PiA-LO}
\end{align}
where $\tilde\phi(\omega,\mu)
=\omega\int_0^1 du\,\phi(u\omega,\bar u\omega,\mu)$. The Ioffe-type $\Xi$ current projects onto the twist-three LCDAs $\phi_3^{+-}+\phi_3^{-+}$ on the leading $\frac{\slashed{\bar n}}{2}\Gamma_i^A u_{\Xi_b}$ structure; we retain the power-suppressed twist-two $\phi_2$ structure as an independent consistency check of the one-loop matching.

\subsubsection{NLO factorization}

\begin{figure}[tbp]
	\centering
	\includegraphics[width=0.98\textwidth]{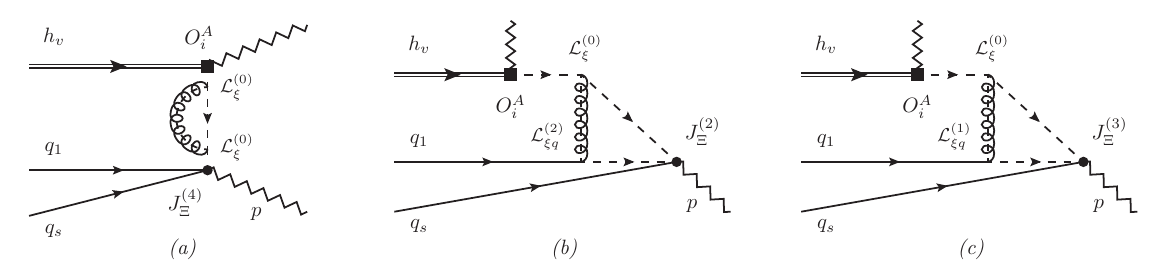}
	\caption{One-loop diagrams for $\Pi_A(\bar{n}\cdot p)$ in the light-cone gauge: (a)~hard-collinear self-energy, (b)~spectator exchange with $J_\Xi^{(2)}$ and $\mathcal{L}_{\xi q}^{(2)}$, and (c)~spectator exchange with $J_\Xi^{(3)}$ and $\mathcal{L}_{\xi q}^{(1)}$. Dashed coiled lines denote hard-collinear gluons; symmetric attachments to $q_s$ in (b) and (c) are understood.}
	\label{fig:feyn-A-nlo}
\end{figure}

We work in dimensional regularization  and choose the light-cone gauge $n\cdot A_{hc}=0$, in which the collinear Wilson lines reduce to unity. For diagram~(a) in Fig.~\ref{fig:feyn-A-nlo}, the partonic amplitude takes the form
\begin{align}
	F_A^{(1a)}(\bar{n}\cdot p)
	&= \frac{i}{2}\int d^4x\,d^4y\,d^4z\,e^{ip\cdot x}\,\langle 0|T\bigl\{J_\Xi^{(4)}(x),\,i\mathcal{L}_\xi^{(0)}(y),\,i\mathcal{L}_\xi^{(0)}(z),\,O_i^A(0)\bigr\}|q_d(k_1)q_s(k_2)h_v\rangle \nn
	&=a_s\sum_{X} J_X^{(1a)}\otimes\langle\mathcal{O}_X\rangle^{(0)}\,,
	\label{eq:FA-class1}
\end{align}
where $a_s = \alpha_s(\mu) C_F/(4\pi)$ and $J_X^{(1a)} = J_X^{(0)}\mathcal{J}^{(1a)}$ multiplies all tree-level operators $\mathcal{O}_{1,2}^{(\pm)}$ by the universal factor~\cite{DeFazio:2007hw,Gao:2019lta}
\begin{align}
	\mathcal{J}^{(1a)}
	=\frac{4}{\epsilon^2}+\frac{4L+3}{\epsilon}
	+2L^2+3L-\frac{\pi^2}{3}+7\,,
\end{align}
with $L = \ln\frac{\mu^2}{n\cdot p\, (\omega-\bar n\cdot p)}$.

For diagram~(b) in Fig.~\ref{fig:feyn-A-nlo}, the spectator-exchange contribution involves $J_\Xi^{(2)}$ with one insertion each of $\mathcal{L}_{\xi q}^{(2)}$ and $\mathcal{L}_\xi^{(0)}$, evaluated using the subleading-power SCET Feynman rules of Ref.~\cite{Beneke:2018rbh}. Expanding to first order in the transverse spectator momenta $k_{1\perp}$ and $k_{2\perp}$, we obtain
\begin{align}
	F_A^{(1b)}(\bar{n}\cdot p)
	&= i\int d^4x\,d^4y\,d^4z\,e^{ip\cdot x}\,\langle 0|T\bigl\{J_\Xi^{(2)}(x),\,i\mathcal{L}_{\xi q}^{(2)}(y),\,i\mathcal{L}_\xi^{(0)}(z),\,O_i^A(0)\bigr\}|q_d(k_1)q_s(k_2)h_v\rangle \nn
	&= a_s\Bigl[
	J_1^{(-,1b)}\otimes\langle\mathcal{O}_1^{(-)}\rangle^{(0)}
	+ J_1^{(+,1b)}\otimes\langle\mathcal{O}_1^{(+)}\rangle^{(0)}
	+ J_2^{(-,1b)}\otimes\langle\mathcal{O}_2^{(-)}\rangle^{(0)} \nn
	&\qquad + J_{1,\perp d}^{(1b)}\otimes\langle\mathcal{O}_{1,\perp d}\rangle^{(0)}
	+ J_{1,\perp s}^{(1b)}\otimes\langle\mathcal{O}_{1,\perp s}\rangle^{(0)}
	+ J_{2,\perp s}^{(1b)}\otimes\langle\mathcal{O}_{2,\perp s}\rangle^{(0)}
	\Bigr]\,,
	\label{eq:FA-class2}
\end{align}
where the $\mathcal{O}(k_\perp)$ terms generate three transverse-derivative operators absent at tree level,
\begin{align}
	\mathcal O_{1,\perp d}
	&=\int_\tau\epsilon_{abc}\bigl[(iD_{s\perp}^\alpha q_d^a)^T C(1,\gamma_5)\frac{\slashed{\bar n}}{2} \gamma_{\perp\alpha}q_s^b\bigr]
	\,(\gamma_5,1)\frac{\slashed{\bar n}}{2}\Gamma_i^A h_v^c\,,\nn
	\mathcal O_{1,\perp s}
	&=\int_\tau\epsilon_{abc}\bigl[q_d^{T,a}C(1,\gamma_5)\frac{\slashed{\bar n}}{2}(i\slashed D_{s\perp}q_s^b)\bigr]
	\,(\gamma_5,1)\frac{\slashed{\bar n}}{2}\Gamma_i^A h_v^c\,,\nn
	\mathcal O_{2,\perp s}
	&=\int_\tau\epsilon_{abc}\bigl[q_d^{T,a}C(1,\gamma_5)\frac{\slashed{\bar n}}{2}\Gamma_i^A h_v^c\bigr]
	\,(\gamma_5,1)\frac{\slashed{\bar n}}{2}(i\slashed D_{s\perp}q_s^b)\,.
	\label{eq:A-derivatives}
\end{align}
The matching kernels in Eq.~\eqref{eq:FA-class2} read
\begin{align}
	J_1^{(-,1b)} &= -J^{(0)}\mathcal{J}_1^{(1b)}(\eta_1)\,, &
	J_1^{(+,1b)} &= -J^{(0)}\mathcal{J}_1^{(1b)}(\eta_2)\,, &
	J_2^{(-,1b)} &= -J_1^{(-,1b)}\,, \nn
	J_{1,\perp d}^{(1b)} &= -J^{(0)}\mathcal{J}_{1,\perp}^{(1b)}(\eta_2,\omega_1)\,, &
	J_{1,\perp s}^{(1b)} &= J^{(0)}\mathcal{J}_{1,\perp}^{(1b)}(\eta_1,\omega_2)\,, &
	J_{2,\perp s}^{(1b)} &= -J_{1,\perp s}^{(1b)}\,,
	\label{eq:A-derivative-jets}
\end{align}
where $\eta_j = (\omega_j-\bar n\cdot p)/(\omega-\bar n\cdot p)$ ($j=1,2$), with
\begin{align}
	\mathcal{J}_1^{(1b)}(\eta_1) &= -\frac{1}{\epsilon^2} + \frac{1}{\epsilon}\!\left(-L - \frac{1}{2} + \frac{\eta_1 - 2}{\eta_1 - 1}\ln\eta_1\right)
	- \frac{1}{2}L^2 + \left(-\frac{1}{2} + \frac{\eta_1 - 2}{\eta_1 - 1}\ln\eta_1\right)L \nn
	&\quad - \frac{\eta_1 - 2}{2(\eta_1 - 1)}\ln^2\eta_1 - \frac{4 - \eta_1}{2(\eta_1 - 1)}\ln\eta_1 + \frac{\pi^2}{12} - 1\,, \nn
	\mathcal{J}_{1,\perp}^{(1b)}(\eta,w) &=
	\frac{1-\eta+\ln\eta}{w(\eta-1)}
	\left(\frac{1}{\epsilon}+L-\frac12\ln\eta+\frac52\right)
	+\frac{\ln\eta}{2w}\,.
\end{align}

For diagram~(c) in Fig.~\ref{fig:feyn-A-nlo}, the spectator-exchange contribution involving $J_\Xi^{(3)}$ with one insertion each of $\mathcal{L}_{\xi q}^{(1)}$ and $\mathcal{L}_\xi^{(0)}$ yields
\begin{align}
	F_A^{(1c)}(\bar{n}\cdot p)
	&= i\int d^4x\,d^4y\,d^4z\,e^{ip\cdot x}\,\langle 0|T\bigl\{J_\Xi^{(3)}(x),\,i\mathcal{L}_{\xi q}^{(1)}(y),\,i\mathcal{L}_\xi^{(0)}(z),\,O_i^A(0)\bigr\}|q_d(k_1)q_s(k_2)h_v\rangle \nn
	&= a_s\Bigl[
	J_1^{(-,1c)}\otimes\langle\mathcal{O}_1^{(-)}\rangle^{(0)}
	+ J_1^{(+,1c)}\otimes\langle\mathcal{O}_1^{(+)}\rangle^{(0)} \nn
	&\qquad + J_2^{(-,1c)}\otimes\langle\mathcal{O}_2^{(-)}\rangle^{(0)}
	+ J_2^{(+,1c)}\otimes\langle\mathcal{O}_2^{(+)}\rangle^{(0)}
	\Bigr]\,,
	\label{eq:FA-class3}
\end{align}
where
\begin{align}
	J_1^{(-,1c)} &= -J^{(0)}\mathcal{J}_1^{(1c)}(\eta_2)\,, \quad J_1^{(+,1c)} = -J^{(0)}\mathcal{J}_1^{(1c)}(\eta_1)\,, \nn J_2^{(-,1c)} &= J^{(0)}\mathcal{J}_2^{(-,1c)}(\eta_2)\,, \quad J_2^{(+,1c)} = J^{(0)}\mathcal{J}_2^{(+,1c)}(\eta_1,\eta_2)\,,
\end{align}
and
\begin{align}
	\mathcal{J}_1^{(1c)}(\eta_2) &= -\frac{1}{\epsilon^2} + \frac{1}{\epsilon}\!\left(-L - \frac{3}{2} + \frac{\eta_2}{\eta_2 - 1}\ln\eta_2\right)
	- \frac{1}{2}L^2 + \left(-\frac{3}{2} + \frac{\eta_2}{\eta_2 - 1}\ln\eta_2\right)L \nn
	&\quad - \frac{\eta_2}{2(\eta_2 - 1)}\ln^2\eta_2 + \frac{3\eta_2}{2(\eta_2 - 1)}\ln\eta_2 + \frac{\pi^2}{12} - 3\,, \nn
	\mathcal{J}_2^{(-,1c)}(\eta_2) &= -\frac{1}{\epsilon^2} + \frac{1}{\epsilon}\!\left(-L + \frac{\eta_2}{\eta_2 - 1}\ln\eta_2\right)
	- \frac{1}{2}L^2 + \frac{\eta_2}{\eta_2 - 1}\ln\eta_2\,L \nn
	&\quad - \frac{\eta_2}{2(\eta_2 - 1)}\ln^2\eta_2 + \frac{\pi^2}{12} - 1\,, \nn
	\mathcal{J}_2^{(+,1c)}(\eta_1,\eta_2) &= \mathcal{J}_1^{(1c)}(\eta_1) + \mathcal{J}_2^{(-,1c)}(\eta_2) \,.
\end{align}

Summing Eqs.~\eqref{eq:FA-class1}, \eqref{eq:FA-class2}, and~\eqref{eq:FA-class3} yields the total bare one-loop matching kernels of the operators in Eq.~\eqref{eq:A-operators},
\begin{align}
	J_{1,\mathrm{tot}}^{(-,1)}
	&=-J^{(0)}\bigl[\mathcal{J}^{(1a)}+\mathcal{J}_1^{(1b)}(\eta_1)+\mathcal{J}_1^{(1c)}(\eta_2)\bigr]\,,\nn
	J_{1,\mathrm{tot}}^{(+,1)}
	&=-J^{(0)}\bigl[\mathcal{J}^{(1a)}+\mathcal{J}_1^{(1b)}(\eta_2)+\mathcal{J}_1^{(1c)}(\eta_1)\bigr]\,,\nn
	J_{2,\mathrm{tot}}^{(-,1)}
	&=J^{(0)}\bigl[\mathcal{J}^{(1a)}+\mathcal{J}_1^{(1b)}(\eta_1)+\mathcal{J}_2^{(-,1c)}(\eta_2)\bigr]\,,\nn
	J_{2,\mathrm{tot}}^{(+,1)}
	&=J^{(0)}\bigl[\mathcal{J}^{(1a)}+\mathcal{J}_2^{(+,1c)}(\eta_1,\eta_2)\bigr]\,,
	\label{eq:A-local-matching}
\end{align}
together with the derivative kernels in Eq.~\eqref{eq:A-derivative-jets}. 
Projecting the transverse-derivative operators~\eqref{eq:A-derivatives} onto the $\Xi_b$ state via Eqs.~\eqref{eq:M1-proj} and~\eqref{eq:M2-proj} gives
\begin{align}
	\langle\mathcal O_{1,\perp d}\rangle
	&=-\frac{f_{\Xi_b}^{(1)}}{2}\,\frac{\slashed{\bar n}}{2}\Gamma_i^A u_{\Xi_b}(v,s)\int_0^{\omega_1}dt\,\phi_3^{(i)}(t,\omega_2)\,,\nn
	\langle\mathcal O_{1,\perp s}\rangle
	&=+\frac{f_{\Xi_b}^{(1)}}{2}\,\frac{\slashed{\bar n}}{2}\Gamma_i^A u_{\Xi_b}(v,s)\int_0^{\omega_2}dt\,\phi_3^{(ii)}(\omega_1,t)\,,\quad
	\langle\mathcal O_{2,\perp s}\rangle=0\,.
	\label{eq:A-derivative-matrix}
\end{align}

We now insert Eqs.~\eqref{eq:A-tree-projections}, \eqref{eq:A-derivative-jets}, \eqref{eq:A-local-matching}, and~\eqref{eq:A-derivative-matrix} into Eq.~\eqref{eq:A-factorization} and apply the Wandzura--Wilczek (WW) relations~\eqref{eq:WW-rel}. After $\overline{\mathrm{MS}}$ subtraction of the UV and IR poles, the renormalized correlation function (at $\nu=\mu$) reads
\begin{align}
	\Pi_A^{\rm ren}(\bar n\cdot p,\mu)
	&=\int_0^\infty d\omega_1\int_0^\infty d\omega_2\,
	\frac{1}{\omega-\bar n\cdot p}\bigg\{
	\frac{f_{\Xi_b}^{(1)}(\mu)}{2}\frac{\slashed{\bar n}}{2}
	\sum_{\rho\in\{+-,-+\}}\big(1+a_s\mathcal{J}_1^\rho\big)
	\phi_3^\rho(\omega_1,\omega_2,\mu)\nn
	&\quad + f_{\Xi_b}^{(2)}(\mu)\frac{\slashed n\slashed{\bar n}}{4}
	\big(1+a_s\mathcal{J}_2\big)\phi_2(\omega_1,\omega_2,\mu)\bigg\}
	\Gamma_i^A u_{\Xi_b}(v,s)+\mathcal O(\alpha_s^2)\,,
	\label{eq:PiA-ren}
\end{align}
where  the renormalized one-loop jet functions are given by
\begin{align}
	\mathcal{J}_1^{+-}(\omega_1,\omega_2,\mu) &= L^2 + \left(\ln\eta_1 + \frac{\eta_2}{\eta_2-1}\ln\eta_2\right)L
	- \frac{1}{2}\ln^2\eta_1 - \frac{\eta_2}{2(\eta_2-1)}\ln^2\eta_2 \nn
	&\quad + \frac{3\eta_1 - 1}{2(\eta_1-1)}\ln\eta_1 + \frac{3\eta_2}{2(\eta_2-1)}\ln\eta_2 - \frac{\pi^2}{6} + \frac{1}{2}\,, \nn
	\mathcal{J}_1^{-+}(\omega_1,\omega_2,\mu) &= \mathcal{J}_1^{+-}(\omega_1,\omega_2,\mu)\Big|_{\eta_1 \leftrightarrow \eta_2}\,, \nn
	\mathcal{J}_2(\omega_1,\omega_2,\mu) &= L^2 + \left(\frac{3}{2} + \frac{\eta_1}{\eta_1-1}\ln\eta_1 + \frac{\eta_2}{\eta_2-1}\ln\eta_2\right)L \nn
	&\quad - \frac{\eta_1}{2(\eta_1-1)}\ln^2\eta_1 - \frac{\eta_2}{2(\eta_2-1)}\ln^2\eta_2
	+ \frac{3\eta_1}{2(\eta_1-1)}\ln\eta_1 - \frac{\pi^2}{6} + 3\,.
	\label{eq:Jet-NLO}
\end{align}
At leading power in SCET, light-quark masses do not enter the hard-collinear matching; combined with the exchange property $\mathcal{O}_1^{(-)} \leftrightarrow -\mathcal{O}_1^{(+)}$ of the spectator-diquark bilinear under $q_d(k_1) \leftrightarrow q_s(k_2)$, this ensures $\mathcal{J}_1^{-+} = \mathcal{J}_1^{+-}|_{\eta_1 \leftrightarrow \eta_2}$. By contrast, $\mathcal{J}_2$ is asymmetric in $\eta_1$ and $\eta_2$ because $q_d$ and $q_s$ enter $\mathcal{O}_2^{(\pm)}$ in inequivalent Dirac structures.

\subsubsection{Factorization-scale independence}

The one-loop scale dependence of the hard matching coefficient reads~\cite{Beneke:2004rc,Ali:2006ew}
\begin{align}
	\frac{d\ln C_i^A(n\cdot p,\mu)}{d\ln\mu}
	= a_s\Big(-4\ln\frac{\mu}{n\cdot p}-5\Big)+\mathcal O(\alpha_s^2)\,.
\end{align}
Combining this equation with the jet functions~\eqref{eq:Jet-NLO} and the evolution equations for the LCDA convolutions~\eqref{eq:rge-phi3-mom} and~\eqref{eq:rge-phi2-mom}, we find that the logarithms cancel in both Dirac structures. The remaining anomalous dimension is the same,
\begin{align}
	\frac{d}{d\ln\mu}\big[C_i^A(n\cdot p,\mu)\Pi_A^{\rm ren}(\bar n\cdot p,\mu)\big]
	=3\,a_s\, C_i^A(n\cdot p,\mu)\,\Pi_A^{\rm ren}(\bar n\cdot p,\mu)+\mathcal O(\alpha_s^2)\,.
	\label{eq:scale-check}
\end{align}
This matches the one-loop renormalization-group (RG) running of the $\Xi$-baryon interpolating current~\cite{Krankl:2011gch,Gracey:2012gx},
\begin{align}
	\frac{d\ln\lambda_\Xi(\mu)}{d\ln\mu}=3a_s+\mathcal O(\alpha_s^2)\,,
	\label{eq:gamma-JXi}
\end{align}
so that the product $C_i^A(n\cdot p,\mu)\,\xi_\Xi(n\cdot p,\mu)$ is independent of $\mu$ at $\mathcal{O}(\alpha_s)$.

\subsection{NLO light-cone sum rule for the A-type soft form factor}
\label{subsec:lcsr-A-sum-rule}

We isolate the leading Dirac structure $\frac{\slashed{\bar n}}{2}\Gamma_i^A u_{\Xi_b}(v,s)$ of the correlation function~\eqref{eq:PiA-ren} and denote its scalar coefficient by $\Pi_{A,1}(\bar n\cdot p)$. Inserting a complete set of intermediate hadronic states and applying Eqs.~\eqref{eq:def-xi} and~\eqref{eq:lambdaXi-def} yields the hadronic dispersion relation,
\begin{align}
	\Pi_{A,1}^{\rm had}(\bar n\cdot p)=
	\frac{\lambda_\Xi(\nu)\,\xi_\Xi(n\cdot p,\mu)}{m_\Xi^2/(n\cdot p)-\bar n\cdot p}
	+\int_0^\infty\frac{d\omega'}{\omega'-\bar n\cdot p}\,\rho_A^{\rm exc}(\omega')\,,
	\label{eq:PiA-had}
\end{align}
where $\rho_A^{\rm exc}(\omega')$ collects the contributions of all excited and continuum states.

On the partonic side, the same projection of Eq.~\eqref{eq:PiA-ren} admits the dispersion representation
\begin{align}
	\Pi_{A,1}^{\rm OPE}(\bar n\cdot p)
	&=\int_0^\infty\frac{d\omega'}{\omega'-\bar n\cdot p}\,
	\rho_A^{\rm OPE}(\omega',\mu,\nu)\,,\nn
	\rho_A^{\rm OPE}(\omega',\mu,\nu)
	&=\frac{f_{\Xi_b}^{(1)}(\mu)}{2}
	\sum_{\rho\in\{+-,-+\}}\Big[
	\tilde\phi_3^\rho(\omega',\mu)
	+a_s\tilde\phi_{3,\rm eff}^\rho(\omega',\mu,\nu)\Big]
	+\mathcal O(\alpha_s^2)\,,
	\label{eq:PiA-OPE}
\end{align}
where the tree-level term follows from Eq.~\eqref{eq:PiA-LO}. Evolving $J_\Xi$ from $\mu$ to $\nu$ according to Eq.~\eqref{eq:gamma-JXi} adds $3\ln(\nu/\mu)$ to $\mathcal{J}_1^\rho$. We then take the discontinuity of $\Pi_{A,1}^{\rm ren}$ in $\bar n\cdot p$. Omitting the LCDA scale argument $\mu$, we find
\begin{align}
	&\quad\tilde\phi_{3,\rm eff}^{+-}(\omega',\mu,\nu)\nn
	&=\int_0^{\omega'}d\omega\left[\frac{2}{\omega-\omega'}\ln\frac{\mu^2}{n\cdot p\,(\omega'-\omega)}\right]_+
	\tilde\phi_3^{+-}(\omega)
	+\left[\ln^2\frac{\mu^2}{n\cdot p\,\omega'}+3\ln\frac{\nu}{\mu}-\frac{\pi^2}{2}+\frac12\right]
	\tilde\phi_3^{+-}(\omega')\nn
	&\quad+\int_0^{\omega'}d\omega_1\int_{\omega_1}^{\omega'}d\omega
	\left[\frac{1}{\omega'-\omega}\ln\frac{\omega'-\omega}{\omega'-\omega_1}\right]_+\phi_3^{+-}(\omega_1,\omega-\omega_1)\nn
	&\quad+\int_0^{\omega'}d\omega_1\int_{\omega'}^\infty d\omega
	\biggl\{\frac{1}{\omega-\omega_1}\nn
	&\qquad+\left[\left(\ln\frac{\mu^2}{n\cdot p\,(\omega'-\omega_1)}+\frac32\right)\ln\frac{\omega-\omega'}{\omega'-\omega_1}-\frac{\pi^2}{3}\right]\partial_\omega\biggr\}
	\phi_3^{+-}(\omega_1,\omega-\omega_1)\nn
	&\quad+\int_0^{\omega'}d\omega_2\int_{\omega_2}^{\omega'}d\omega
	\biggl\{\left[\frac{1}{\omega'-\omega}\ln\frac{\omega'-\omega}{\omega'-\omega_2}\right]_++\frac{1}{\omega-\omega_2}\ln\frac{\omega'-\omega}{\omega'-\omega_2}\biggr\}
	\phi_3^{+-}(\omega-\omega_2,\omega_2)\nn
	&\quad+\int_0^{\omega'}d\omega_2\int_{\omega'}^\infty d\omega
	\biggl\{\frac{1}{\omega-\omega_2}\left(\ln\frac{\mu^2}{n\cdot p\,(\omega'-\omega_2)}+\frac32\right)\nn
	&\qquad+\left[\left(\ln\frac{\mu^2}{n\cdot p\,(\omega'-\omega_2)}+\frac32\right)\ln\frac{\omega-\omega'}{\omega'-\omega_2}-\frac{\pi^2}{3}\right]\partial_\omega\biggr\}
	\phi_3^{+-}(\omega-\omega_2,\omega_2)\,, \nn
	&\tilde\phi_{3,\rm eff}^{-+}(\omega',\mu,\nu)
	=\tilde\phi_{3,\rm eff}^{+-}(\omega',\mu,\nu)
	\Big|_{\phi_3^{+-}(x,y)\,\to\,\phi_3^{-+}(y,x)}\,,
	\label{eq:phi3eff}
\end{align}
where the plus distribution is defined by
\begin{align}
	\int_a^{\omega'}d\omega\,[f(\omega,\omega')]_+g(\omega)
	=\int_a^{\omega'}d\omega\,f(\omega,\omega')\,[g(\omega)-g(\omega')]\,.
\end{align}

We equate the hadronic and partonic dispersion relations~\eqref{eq:PiA-had} and~\eqref{eq:PiA-OPE} and apply quark-hadron duality. After the Borel transformation, the NLO LCSR for the leading A-type soft form factor reads
\begin{align}
	&\quad\lambda_\Xi(\nu)\,\xi_\Xi(n\cdot p,\mu)\,e^{-m_\Xi^2/M^2} \nn
	& =\frac{f_{\Xi_b}^{(1)}(\mu)}{2}
	\int_0^{\omega_s}d\omega'\,e^{-\omega'/\omega_M}
	\sum_{\rho\in\{+-,-+\}}\Big[
	\tilde\phi_3^\rho(\omega',\mu)
	+a_s\tilde\phi_{3,\rm eff}^\rho(\omega',\mu,\nu)\Big]\,,
\end{align} 
where $\omega_s = s_0/(n\cdot p)$ and $\omega_M = M^2/(n\cdot p)$ denote the rescaled continuum threshold and Borel parameter, respectively.

\subsection{Light-cone sum rules for the B-type and C-type form factors}
\label{subsec:lcsr-BC}

\begin{figure}[tbp]
	\centering
	\includegraphics[width=0.88\textwidth]{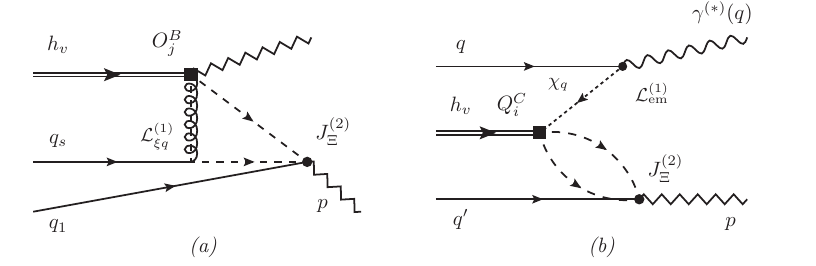}
	\caption{LO diagrams for (a)~$\Pi_B(u,\bar{n}\cdot p)$ and (b)~$\Pi_{C,i}(u,\bar{n}\cdot p)$. In (b), $(q, q')$ denotes $(q_1, q_s)$ or $(q_s, q_1)$.}
	\label{fig:feyn-BC}
\end{figure}

To evaluate the subleading B-type form factor $\Delta\xi_\Xi^B(u, n\cdot p)$ in Eq.~\eqref{eq:def-xi}, we consider the correlation function
\begin{align}
	\Pi_B(u, \bar{n}\cdot p) = i\,n\cdot p \int d^4x\, e^{ip\cdot x} \int \frac{da}{2\pi}\, e^{-iu\,n\cdot p\,a}\,
	\langle 0 | T\{J_\Xi(x), O_j^B(a)\} | \Xi_b(v, s) \rangle\,.
\end{align}
As shown in Fig.~\ref{fig:feyn-BC}(a), the hard-collinear gluon emitted from $O_j^B$ is absorbed by a soft spectator quark via a single insertion of $\mathcal{L}_{\xi q}^{(1)}$ together with $J_\Xi^{(2)}$ at LO. Of the three resulting contractions, the two terms with a light-quark diquark carrying $\gamma_\perp^\nu$ vanish by transverse rotational invariance, while the remaining contraction projects onto the twist-two $\Xi_b$ LCDA $\phi_2(\omega_1, \omega_2)$, yielding
\begin{align}
	&\quad \Pi_{B}^{(0)}(u, \bar{n}\cdot p)\nn
	&=i\, n\cdot p \int d^4x\, e^{ip\cdot x} \int d^4y  \int \frac{da}{2\pi} \,e^{-iu\,n\cdot p\,a}\, \langle 0| T\{J_\Xi^{(2)}(x), i\mathcal{L}_{\xi q}^{(1)}(y), O_j^B(a)\} |\Xi_b(v,s) \rangle\nn
	&= \frac{a_s}{2}\,(n\cdot p)\,\bar{u}\,\theta(u)\theta(\bar{u})\,f_{\Xi_b}^{(2)} 
	 \int_0^\infty d\omega_1 \int_0^\infty d\omega_2\,\frac{\phi_2(\omega_1,\omega_2)}{\omega_2}
	\ln\frac{\omega - \bar{n}\cdot p}{\omega_1 - \bar{n}\cdot p}\,
	\frac{\slashed{\bar{n}}}{2}\gamma_\perp^\nu\Gamma_{j,\nu}^B u_{\Xi_b}(v, s)\,.
\end{align}
Following the same procedure as in Sec.~\ref{subsec:lcsr-A-sum-rule}, we obtain
\begin{align}
	&\quad\lambda_\Xi(\nu)\,M_{\Xi_b}\,\Delta\xi_\Xi^B(u, n\cdot p)\,e^{-m_\Xi^2/M^2} \nn
	&= \frac{a_s}{2}\,(n\cdot p)\,\bar{u}\,\theta(u)\theta(\bar{u})\,f_{\Xi_b}^{(2)} 
	\int_0^{\omega_s} d\omega'\, e^{-\omega'/\omega_M}
	\int_0^{\omega'} d\omega_1 \int_{\omega'}^\infty d\omega\, \frac{\phi_2(\omega_1, \omega - \omega_1)}{\omega - \omega_1}\,.
\end{align}
Because $\Delta\xi_\Xi^B$ arises from hard-collinear gluon exchange at $\mathcal{O}(\alpha_s)$, its contribution is suppressed relative to the leading A-type soft form factor $\xi_\Xi$.

For the nonfactorizable C-type form factors $\Delta_i\xi_\Xi^C(u, n\cdot p)$ in Eq.~\eqref{eq:def-xi}, we introduce the photon-emission correlation function
\begin{align}
	\Pi_{C,i}(u, \bar{n}\cdot p) = i\,n\cdot p \int d^4x\, e^{ip\cdot x} \int \frac{da}{2\pi}\, e^{-iu\,n\cdot p\,a}\,
	\langle \gamma^{(*)}(q, \lambda) | T\{J_\Xi(x), Q_i^C(0, a, 0)\} | \Xi_b(v, s) \rangle\,.
	\label{eq:PiC-def}
\end{align}
In Fig.~\ref{fig:feyn-BC}(b), the anti-hard-collinear spectator $\chi_q$ ($q\in\{q_1,s\}$) emits the real or virtual photon, while the hard-collinear fields contract with $J_\Xi^{(2)}$ to form a one-loop bubble. Its UV pole is polynomial in $\bar n\cdot p$ and therefore has no discontinuity. The resulting spectral density depends on the soft functions $\chi_3^{(0)}$ and $\chi_Y$ (Appendix~\ref{appendix-A}), in which the two spectator fields lie along opposite light-cone directions; analogous soft functions appear in $\bar B_{d,s}\to\gamma\gamma$~\cite{Qin:2022rlk,Huang:2023jdu}. From the chiral and color structure of Eq.~\eqref{eq:QC}, the form factors satisfy
\begin{align}
	\Delta_1\xi_\Xi^C(u, n\cdot p) &= \Delta_2\xi_\Xi^C(u, n\cdot p) = 0\,, \nn
	\Delta_3\xi_\Xi^C(u, n\cdot p) &= -\Delta_4\xi_\Xi^C(u, n\cdot p) = -\Delta\xi_\Xi^C(u, n\cdot p)\,.
\end{align}
After matching onto the hadronic pole and applying the Borel transformation, we obtain
\begin{align}
	\lambda_\Xi(\nu)\,M_{\Xi_b}^2\,\Delta\xi_\Xi^C(u, n\cdot p)\,e^{-m_\Xi^2/M^2}
	&= \frac{f_{\Xi_b}^{(1)}}{4\pi^2}\,(n\cdot p)^2\,u\bar{u}\,\theta(u)\theta(\bar{u})
	\int_0^{\omega_s} d\omega\,e^{-\omega/\omega_M} \nn
	&\quad \times \biggl[
	Q_{q_1}\int_0^\omega d\omega_2 \int_{-\infty}^\infty d\bar{\omega}_1\,
	\frac{\chi_3^{(0)}(\bar{\omega}_1, \omega_2) - \chi_Y(\bar{\omega}_1, \omega_2)}{n\cdot q - \bar{\omega}_1 + i0} \nn
	&\quad + Q_s\int_0^\omega d\omega_1 \int_{-\infty}^\infty d\bar{\omega}_2\,
	\frac{\chi_3^{(0)}(\omega_1, \bar{\omega}_2) - \chi_Y(\omega_1, \bar{\omega}_2)}{n\cdot q - \bar{\omega}_2 + i0}
	\biggr]\,,
	\label{eq:lcsr-C}
\end{align}
where $n\cdot q = M_{\Xi_b} - n\cdot p \simeq q^2/M_{\Xi_b}$.
For symmetric soft functions, such as those in Eq.~\eqref{eq:exp-model}, the two integrals in Eq.~\eqref{eq:lcsr-C} are equal, giving the charge factor $Q_d+Q_s=-2/3$ for $\Xi_b^-$ and $Q_u+Q_s=1/3$ for $\Xi_b^0$. In addition, the matching combination $C_3^C-C_4^C$ contains only the small QCD penguin coefficients $C_{3\text{--}6}$ at tree level, while $C_{1,2,8}$ enter at $\mathcal{O}(\alpha_s)$, which keeps the C-type contribution small.

\section{Numerical analysis and phenomenological predictions}
\label{sec:numerical}

\subsection{Input parameters}
\label{subsec:inputs}

\begin{table}[tbp]
	\begin{ruledtabular}
		\begin{tabular}{cll|cll}
			Parameter & Value & Ref. & Parameter & Value & Ref. \\
			\hline
			$\bar{m}_b(\bar{m}_b)$ & $4.186 \pm 0.006~\mathrm{GeV}$ & \cite{PDG2026} & $m_b^{\mathrm{PS}}(2~\mathrm{GeV})$ & $4.532^{+0.013}_{-0.039}~\mathrm{GeV}$ & \cite{Beneke:2014pta} \\
			$\bar{m}_c(\bar{m}_c)$ & $1.273 \pm 0.005~\mathrm{GeV}$ & \cite{PDG2026} & $m_c^{\mathrm{PS}}(1~\mathrm{GeV})$ & $1.39 \pm 0.05~\mathrm{GeV}$ & \cite{Beneke:2020fot} \\
			$|V_{tb}|$ & $1.002 \pm 0.024$ & \cite{PDG2026} & $|V_{ts}|$ & $0.0415 \pm 0.0009$ & \cite{PDG2026} \\
			\hline
			$M_{\Xi_b^-}$ & $5.797~\mathrm{GeV}$ & \cite{PDG2026} & $M_{\Xi_b^0}$ & $5.792~\mathrm{GeV}$ & \cite{PDG2026} \\
			$m_{\Xi^-}$ & $1.322~\mathrm{GeV}$ & \cite{PDG2026} & $m_{\Xi^0}$ & $1.315~\mathrm{GeV}$ & \cite{PDG2026} \\
			$\tau_{\Xi_b^-}$ & $1.575 \pm 0.021~\mathrm{ps}$ & \cite{PDG2026} & $\tau_{\Xi_b^0}$ & $1.472 \pm 0.016~\mathrm{ps}$ & \cite{PDG2026} \\
			\hline
			$f_{\Xi_b}^{(1,2)}(1~\mathrm{GeV})$ & $0.039 \pm 0.007~\mathrm{GeV}^3$ &  & $\lambda_\Xi(2~\mathrm{GeV})$ & $0.0658 \pm 0.0068~\mathrm{GeV}^3$ & \cite{RQCD:2019hps} \\
			$\omega_0(1~\mathrm{GeV})$ & $0.32^{+0.05}_{-0.04}~\mathrm{GeV}$ &  & $\mu,\,\nu$ & $1.5 \pm 0.5~\mathrm{GeV}$ &  \\
			$M^2$ & $1.4 \pm 0.2~\mathrm{GeV}^2$ &  & $s_0$ & $3.0 \pm 0.1~\mathrm{GeV}^2$ &  \\
		\end{tabular}
	\end{ruledtabular}
	\caption{Input parameters used in our numerical analysis.}
	\label{tab:inputs}
\end{table}
The main input parameters used in our evaluation are summarized in Table~\ref{tab:inputs}. Standard electroweak constants and $\alpha_s(M_Z)$ are taken from the Particle Data Group~\cite{PDG2026}. For the hard matching functions we convert the potential-subtracted (PS) masses to pole masses at first order in $\alpha_s$~\cite{Beneke:1998rk}, 
\begin{align}
	m_Q^{\mathrm{pole}} = m_Q^{\mathrm{PS}}(\mu_f) + \frac{\alpha_s(\bar{m}_b) C_F}{\pi}\,\mu_f\,.
\end{align}
For the coupling in Eq.~\eqref{eq:lambdaXi-def}, the RQCD result~\cite{RQCD:2019hps} $|\lambda_1^\Xi(2~\mathrm{GeV})|=(49.8\pm5.1)\times10^{-3}~\mathrm{GeV}^2$ gives $\lambda_\Xi(2~\mathrm{GeV})=m_{\Xi^-}|\lambda_1^\Xi(2~\mathrm{GeV})|=(0.0658\pm0.0068)~\mathrm{GeV}^3$ in the $\overline{\mathrm{MS}}$ scheme. We have combined the lattice uncertainties in quadrature. The two-loop evolution is
\begin{align}
	\lambda_\Xi(\nu) = \lambda_\Xi(\nu_0)
	\left(\frac{\alpha_s(\nu)}{\alpha_s(\nu_0)}\right)^{\gamma_{J_\Xi}^{(1)}/(2\beta_0)}
	\bigg[1 - \frac{\alpha_s(\nu_0) - \alpha_s(\nu)}{4\pi}\frac{\gamma_{J_\Xi}^{(1)}}{2\beta_0}
	\bigg(\frac{\gamma_{J_\Xi}^{(2)}}{\gamma_{J_\Xi}^{(1)}} - \frac{\beta_1}{\beta_0}\bigg)\bigg]\,,
\end{align}
with $\gamma_{J_\Xi}^{(1)} = -4$ and $\gamma_{J_\Xi}^{(2)} = \frac{100}{3} - \frac{32}{9}n_f$ in the $\overline{\mathrm{MS}}$ scheme of Refs.~\cite{Krankl:2011gch,Gracey:2012gx}.

To determine the heavy-quark effective theory (HQET) decay constant $f_{\Xi_b}^{(1)}(\mu_0)$ at $\mu_0 = 1~\mathrm{GeV}$, we rescale the NLO QCD sum-rule value $f_{\Lambda_b}^{(1)}(1~\mathrm{GeV}) = (0.030 \pm 0.005)~\mathrm{GeV}^3$~\cite{Groote:1997yr} by the LO HQET two-point sum-rule ratio $f_{\Xi_b}^{\mathrm{LO}}/f_{\Lambda_b}^{\mathrm{LO}} \approx 1.31$~\cite{Liu:2007fg}. This gives $f_{\Xi_b}^{(1)}(1~\mathrm{GeV}) = (0.039 \pm 0.007)~\mathrm{GeV}^3$, and we take $f_{\Xi_b}^{(2)}(1~\mathrm{GeV}) = f_{\Xi_b}^{(1)}(1~\mathrm{GeV})$~\cite{Groote:1997yr,Ali:2012pn}.
Similarly, for the exponential LCDA shape parameter $\omega_0$ (Appendix~\ref{appendix-A}), we rescale the $\Lambda_b$ value $\omega_0(\Lambda_b) = 0.280^{+0.047}_{-0.038}~\mathrm{GeV}$ at $\mu_0 = 1~\mathrm{GeV}$~\cite{Wang:2015ndk} (within the range $0.28\text{--}0.30~\mathrm{GeV}$ used in Refs.~\cite{Feldmann:2011xf,Feldmann:2023plv}) by the $SU(3)_F$-breaking slope ratio $\varepsilon_0(\Xi_b)/\varepsilon_0(\Lambda_b) \approx 1.13$~\cite{Ali:2012pn}, which is consistent with the binding-energy ratio $\bar{\Lambda}_{\Xi_b}/\bar{\Lambda}_{\Lambda_b} \approx 1.17$~\cite{Liu:2007fg}. We therefore adopt $\omega_0(\Xi_b) = 0.32^{+0.05}_{-0.04}~\mathrm{GeV}$. 

The decay constants $f_{\Xi_b}^{(1,2)}$ and the $\Xi_b$ LCDAs are evaluated at $\mu_0$ without evolution to $\mu$, since $\ln(\mu/\mu_0)$ is small and the twist-three evolution equation for $\phi_3^{+-,-+}$ has no closed-form analytic solution~\cite{Knodlseder:2011gc,Braun:2014npa}, with strange-quark mass mixing also unknown. The residual $\mu$ dependence is included in our scale uncertainty.
Both the hard-collinear factorization scale $\mu$ and the $\Xi$ baryon current renormalization scale $\nu$ are set to $1.5 \pm 0.5~\mathrm{GeV}$. For the semileptonic transition $\Xi_b \to \Xi \ell^+ \ell^-$, the hard matching scale is taken as $\mu_h = \bar{m}_b$ and varied over $[\bar{m}_b/2, 2\bar{m}_b]$. For $\Xi_b \to \Xi \gamma$, we instead take $\mu_h = m_b^{\mathrm{pole}}$ varied over $[\bar{m}_b, M_{\Xi_b}]$ to reflect the mass scales entering the radiative hard function~\cite{Becher:2005fg}.

\begin{figure}[tbp]
	\centering
	\includegraphics[width=0.47\textwidth]{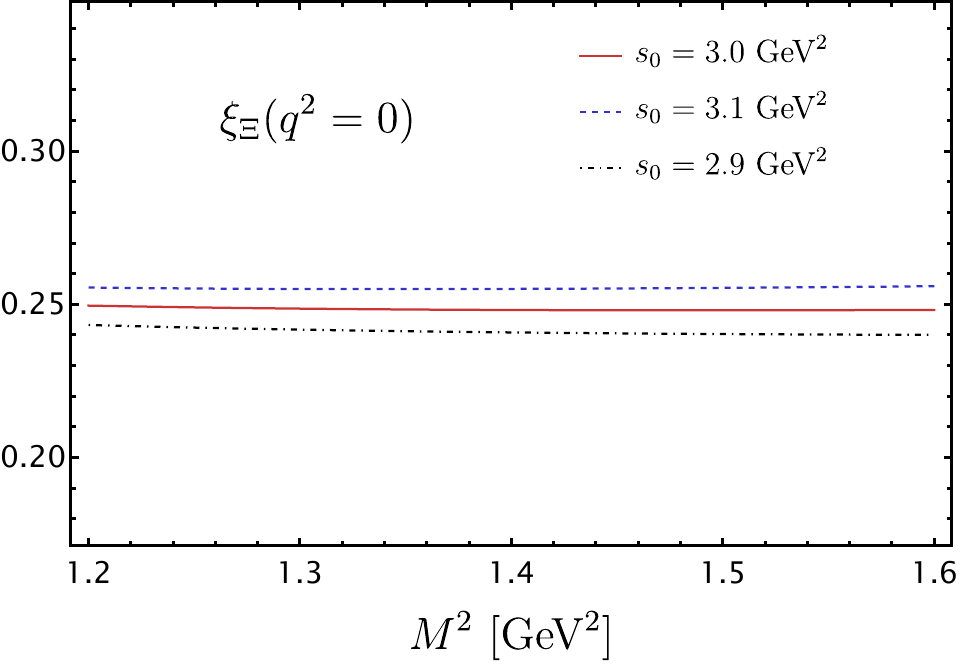}\hfill
	\includegraphics[width=0.47\textwidth]{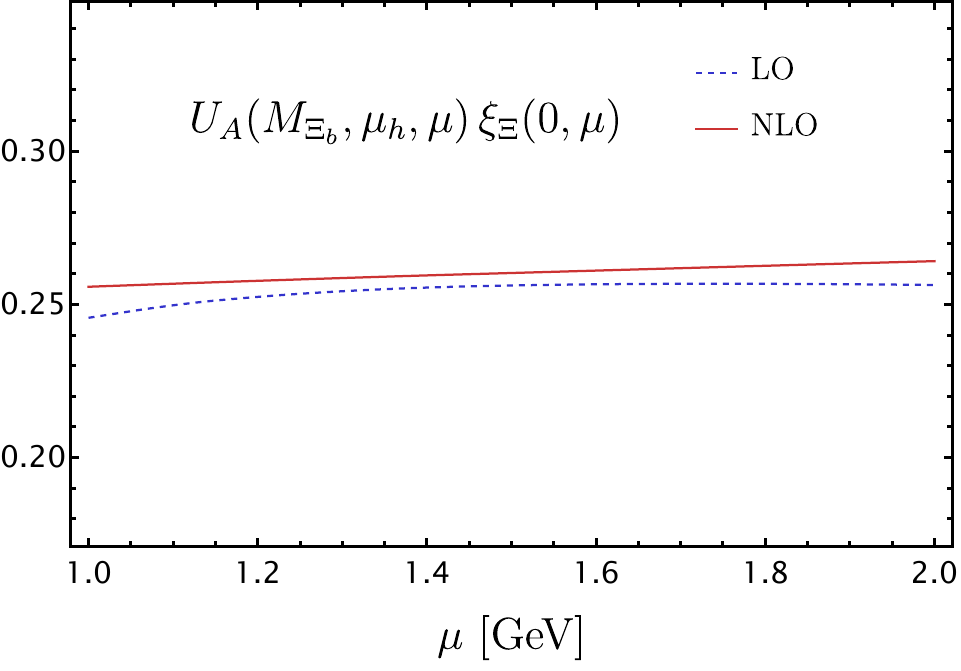}
	\caption{Left: $M^2$ dependence of $\xi_\Xi^{\mathrm{NLO}}(q^2=0)$ at $\mu=1.5~\mathrm{GeV}$ for $s_0 = 2.9,\,3.0,\,3.1~\mathrm{GeV}^2$. Right: $\mu$ dependence of $U_A(M_{\Xi_b},\mu_h,\mu)\,\xi_\Xi(q^2=0,\mu)$ at LO (blue dashed) and NLO (red solid).}
	\label{fig:stability}
\end{figure}
We choose the Borel parameter $M^2$ and continuum threshold $s_0$ by requiring both the continuum fraction $R_{\mathrm{continuum}}$ and the logarithmic slope $|R_{\omega_M}|=|\partial\ln\xi_\Xi/\partial\ln\omega_M|$ to be below $40\%$~\cite{Lu:2025gjt}. For $M^2=(1.4\pm0.2)~\mathrm{GeV}^2$ and $s_0=(3.0\pm0.1)~\mathrm{GeV}^2$, we find $R_{\mathrm{continuum}}<34\%$ and $|R_{\omega_M}|<10\%$ at NLO and maximum recoil. Figure~\ref{fig:stability} shows the $M^2$ dependence of $\xi_\Xi^{\mathrm{NLO}}(q^2=0)$ and the $\mu$ dependence of the product $U_A(M_{\Xi_b},\mu_h,\mu)\,\xi_\Xi(q^2=0,\mu)$. Within the working window, $\xi_\Xi^{\mathrm{NLO}}(q^2=0)$ is stable against variations of $M^2$ and $s_0$, and $U_A(M_{\Xi_b},\mu_h,\mu)\,\xi_\Xi(q^2=0,\mu)$ shows only mild dependence on $\mu$ across $[1.0, 2.0]~\mathrm{GeV}$.  In the following, we write the form factors as functions of $q^2$ rather than $n\cdot p$ (with $q^2 = 0$ corresponding to $n\cdot p = M_{\Xi_b}$) and suppress the scale argument $\mu$ for brevity.

\subsection{Soft form factor $\xi_\Xi(q^2)$}
\label{subsec:ff}

At maximum recoil ($q^2 = 0$), our predictions for the A-type soft form factor at LO and NLO accuracy are
\begin{align}
	\xi_\Xi^{\mathrm{LO}}(0) = 0.244^{+0.093}_{-0.082}\,, \quad
	\xi_\Xi^{\mathrm{NLO}}(0) = 0.248^{+0.080}_{-0.068}\Big|_{\omega_0}{}^{+0.054}_{-0.051}\Big|_{\mathrm{other}} = 0.248^{+0.097}_{-0.085}\,,
	\label{eq:xiXi0}
\end{align}
where the NLO correction $\Delta\xi_\Xi^{\mathrm{NLO}}(0) \equiv \xi_\Xi^{\mathrm{NLO}}(0) - \xi_\Xi^{\mathrm{LO}}(0) = 0.0039$ increases the central value by $1.6\%$. In light-cone gauge the two spectator-exchange diagrams in Fig.~\ref{fig:feyn-A-nlo}(b,c) partially cancel the positive self-energy correction in Fig.~\ref{fig:feyn-A-nlo}(a). The Borel integral further reduces the net contribution of the terms in Eq.~\eqref{eq:phi3eff}.
The uncertainty in $\omega_0$ accounts for about two-thirds of the variance in Eq.~\eqref{eq:xiXi0}. This sensitivity follows from the factor $\omega_0^{-3}e^{-\omega'/\omega_0}$ in the projected twist-three LCDAs. The next largest contributions come from $f_{\Xi_b}^{(1)}$ ($\pm 0.045$) and $\lambda_\Xi$ ($^{+0.029}_{-0.023}$), while varying $M^2$, $s_0$, $\mu$, or $\nu$ individually changes the form factor by less than $3\%$. As stated previously, in the large-recoil symmetry limit all ten QCD form factors reduce to $\xi_\Xi$. For comparison, the LQCD values at $q^2=0$ range from $0.236 \pm 0.065$ for $h_\perp$ and $\tilde h_\perp$ to $0.328 \pm 0.092$ for $f_\perp$~\cite{Farrell:2026swf}, consistent with Eq.~\eqref{eq:xiXi0} within uncertainties.

To assess the sensitivity of $\xi_\Xi(0)$ to the functional form of the $\Xi_b$-baryon LCDA, we compare three twist-three parametrizations,
\begin{align}
	\phi_{3,\mathrm{I}}^{+-}(\omega_1,\omega_2) &= \frac{2\omega_1}{\omega_0^3}\,e^{-(\omega_1+\omega_2)/\omega_0}\,, \nn
	\phi_{3,\mathrm{II}}^{+-}(\omega_1,\omega_2) &= \frac{16\,\omega_1}{\sqrt{\pi}\sigma^3}\,e^{-(\omega_1+\omega_2)^2/\sigma^2}\,,
	\quad \sigma = \frac{4}{\sqrt{\pi}}\omega_0\,, \nn
	\phi_{3,\mathrm{III}}^{+-}(\omega_1,\omega_2) &= \frac{15\,\omega_1\,(2\bar{\Lambda}-\omega_1-\omega_2)^2}{4\bar{\Lambda}^5}\,\theta(2\bar{\Lambda}-\omega_1-\omega_2)\,,
	\quad \bar{\Lambda} = \frac{5}{2}\omega_0\,,
	\label{eq:LCDA-models}
\end{align}
with $\phi_{3,k}^{-+}(\omega_1,\omega_2) = \phi_{3,k}^{+-}(\omega_2,\omega_1)$ ($k = \mathrm{I},\mathrm{II},\mathrm{III}$). We use the exponential model (I) as our default and compare it with the Gaussian (II)~\cite{Wang:2015ndk} and free-parton (III)~\cite{Bell:2013tfa} models. All three satisfy $\int_0^\infty d\omega\,\tilde{\phi}_{3,k}^{\pm\mp}(\omega)=2$, and the  inverse moment $\langle\omega^{-1}\rangle=1/(2\omega_0)$ is fixed at $\omega_0=0.32~\mathrm{GeV}$, which gives $\sigma=0.722~\mathrm{GeV}$ and $\bar\Lambda=0.800~\mathrm{GeV}$.

\begin{figure}[tbp]
	\centering
	\includegraphics[width=0.50\textwidth]{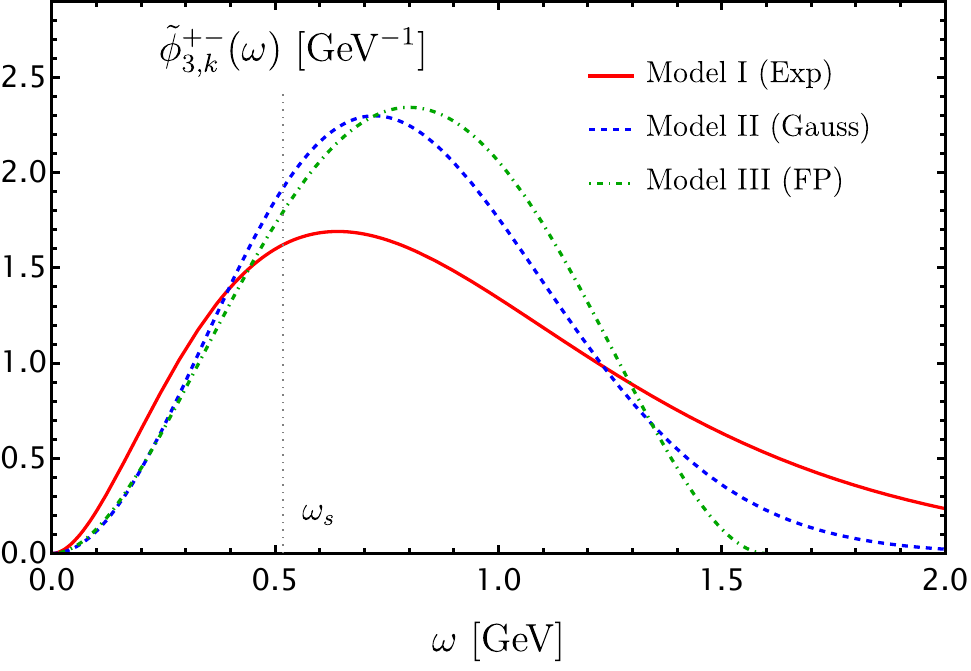}
	\caption{Projected twist-three $\Xi_b$ LCDA $\tilde{\phi}_{3,k}^{+-}(\omega)$ for Models~I (red solid), II (blue dashed), and III (green dot-dashed) in Eq.~\eqref{eq:LCDA-models} at $\omega_0 = 0.32~\mathrm{GeV}$; the vertical dotted line marks $\omega_s \simeq 0.52~\mathrm{GeV}$ at $q^2 = 0$.}
	\label{fig:lcda-models}
\end{figure}

\begin{table}[tbp]
	\begin{ruledtabular}
		\begin{tabular}{lccc}
			LCDA model & $\xi_\Xi^{\mathrm{LO}}(0)$ & $\Delta\xi_\Xi^{\mathrm{NLO}}(0)$ & $\xi_\Xi^{\mathrm{NLO}}(0)$ \\
			\hline
			Model I (Exponential, $\omega_0 = 0.32~\mathrm{GeV}$) & $0.2443$ & $+0.0039$ & $0.2482$ \\
			Model II (Gaussian, $\sigma = 0.722~\mathrm{GeV}$) & $0.2044$ & $-0.0028$ & $0.2015$ \\
			Model III (Free-parton, $\bar{\Lambda} = 0.800~\mathrm{GeV}$) & $0.1981$ & $-0.0038$ & $0.1943$ \\
		\end{tabular}
	\end{ruledtabular}
	\caption{LO and NLO predictions for $\xi_\Xi(0)$ at central inputs for the three $\Xi_b$ LCDA models in Eq.~\eqref{eq:LCDA-models} ($\omega_0 = 0.32~\mathrm{GeV}$).}
	\label{tab:lcda-models}
\end{table}

In Fig.~\ref{fig:lcda-models}, the Gaussian and free-parton distributions lie below the exponential model at small $\omega$ and cross it near $0.395$ and $0.442~\mathrm{GeV}$, respectively. Both give smaller Borel integrals at tree level. The one-loop correction changes sign across the models, from $+1.6\%$ in Model~I to $-1.4\%$ and $-1.9\%$ in Models~II and~III (Table~\ref{tab:lcda-models}). At fixed inverse moment the latter two models lower $\xi_\Xi^{\mathrm{NLO}}(0)$ by $19\%$ and $22\%$, respectively. Both central values lie within the uncertainty band in Eq.~\eqref{eq:xiXi0}.

We also evaluate the $u$-integrated B- and C-type form factors in the exponential model. Because $\Delta\xi_\Xi^B \propto \bar{u}$ and $\Delta\xi_\Xi^C \propto u\bar{u}$ at LO, these integrals determine the full $u$ distributions. Including hadronic and scale uncertainties, we obtain
\begin{align}
	10^4 \int_0^1 du\,\Delta\xi_\Xi^B(u, q^2 = 0) &= 11.34^{+5.89}_{-4.12}\,, \nn
	10^4 \int_0^1 du\,\Delta\xi_\Xi^B(u, q^2 = 2~\mathrm{GeV}^2) &= 12.09^{+6.22}_{-4.35}\,, \nn
	10^4 \int_0^1 du\,\Delta\xi_\Xi^B(u, q^2 = 4~\mathrm{GeV}^2) &= 12.91^{+6.57}_{-4.59}\,, \nn
	10^4 \int_0^1 du\,\Delta\xi_\Xi^B(u, q^2 = 6~\mathrm{GeV}^2) &= 13.79^{+6.93}_{-4.84}\,,
\end{align}
and, for $\Xi_b^- \to \Xi^-$,
\begin{align}
	10^4 \int_0^1 du\,\Delta\xi_\Xi^C(u, q^2 = 0) &= 4.86^{+2.12}_{-1.77}\,, \nn
	10^4 \int_0^1 du\,\Delta\xi_\Xi^C(u, q^2 = 2~\mathrm{GeV}^2) &= \bigl(1.13^{+0.31}_{-0.57}\bigr) + i\,\bigl(5.74^{+2.34}_{-2.07}\bigr)\,, \nn
	10^4 \int_0^1 du\,\Delta\xi_\Xi^C(u, q^2 = 4~\mathrm{GeV}^2) &= \bigl(-1.97^{+1.01}_{-1.22}\bigr) + i\,\bigl(4.00^{+1.06}_{-1.10}\bigr)\,, \nn
	10^4 \int_0^1 du\,\Delta\xi_\Xi^C(u, q^2 = 6~\mathrm{GeV}^2) &= \bigl(-2.52^{+0.91}_{-0.93}\bigr) + i\,\bigl(2.09^{+0.46}_{-0.44}\bigr)\,.
\end{align}

\subsection{Semileptonic decays $\Xi_b \to \Xi \,\mu^+ \,\mu^-$}
\label{subsec:semileptonic}

\begin{table}[tbp]
	\begin{ruledtabular}
		\begin{tabular}{cccccc}
			Observable & $[t_1,\,t_2]\,(\mathrm{GeV}^2)$ & A-type & A+B-type & Total & LQCD~\cite{Farrell:2026swf} \\
			\hline
			\multirow{4}{*}{$\langle d\mathcal{B}/dq^2 \rangle\,(10^{-8}\,\mathrm{GeV}^{-2})$}
			& $[1.1, 2.0]$ & $4.88$ & $4.83$ & $4.82^{+3.54}_{-2.26}{}^{+2.25}_{-1.83}$ & --- \\
			& $[2.0, 4.0]$ & $5.17$ & $5.13$ & $5.13^{+3.65}_{-2.37}{}^{+2.39}_{-1.94}$ & $6.0 \pm 1.7$ \\
			& $[4.0, 6.0]$ & $6.33$ & $6.28$ & $6.28^{+4.29}_{-2.85}{}^{+2.92}_{-2.37}$ & $6.8 \pm 1.6$ \\
			& $[1.1, 6.0]$ & $5.59$ & $5.54$ & $5.54^{+3.89}_{-2.55}{}^{+2.58}_{-2.10}$ & $6.3 \pm 1.7$ \\
			\hline
			\multirow{4}{*}{$\langle A_{\mathrm{FB}} \rangle$}
			& $[1.1, 2.0]$ & $-0.088$ & $-0.089$ & $-0.089^{+0.002}_{-0.003}$ & --- \\
			& $[2.0, 4.0]$ & $-0.020$ & $-0.020$ & $-0.021^{+0.002}_{-0.004}$ & $0.004 \pm 0.042$ \\
			& $[4.0, 6.0]$ & $0.070$ & $0.071$ & $0.069^{+0.002}_{-0.004}$ & $0.117 \pm 0.040$ \\
			& $[1.1, 6.0]$ & $0.011$ & $0.011$ & $0.010^{+0.002}_{-0.004}$ & $0.038 \pm 0.040$ \\
			\hline
			\multirow{4}{*}{$\langle f_L \rangle$}
			& $[1.1, 2.0]$ & $0.857$ & $0.856$ & $0.858^{+0.004}_{-0.006}$ & --- \\
			& $[2.0, 4.0]$ & $0.882$ & $0.881$ & $0.881^{+0.000}_{-0.002}$ & $0.848 \pm 0.039$ \\
			& $[4.0, 6.0]$ & $0.813$ & $0.812$ & $0.812^{+0.002}_{-0.003}$ & $0.761 \pm 0.049$ \\
			& $[1.1, 6.0]$ & $0.846$ & $0.845$ & $0.846^{+0.000}_{-0.002}$ & $0.810 \pm 0.042$ \\
		\end{tabular}
	\end{ruledtabular}
	\caption{Binned predictions for $\langle d\mathcal{B}/dq^2 \rangle$ (in units of $10^{-8}~\mathrm{GeV}^{-2}$), $\langle A_{\mathrm{FB}} \rangle$, and $\langle f_L \rangle$ in $\Xi_b^- \to \Xi^- \mu^+ \mu^-$, compared with LQCD~\cite{Farrell:2026swf} (with the sign of $\langle A_{\mathrm{FB}} \rangle$ reversed to match our convention). For $\langle d\mathcal{B}/dq^2 \rangle$ in the Total column, the first error is from $\omega_0$ and the second combines all other uncertainties.}
	\label{tab:semilep}
\end{table}
Table~\ref{tab:semilep} shows our results for $\Xi_b^-\to\Xi^-\mu^+\mu^-$ from Eq.~\eqref{eq:binned-obs}. Here, we use the bin $[1.1,6.0]~\mathrm{GeV}^2$, which starts above the $\phi(1020)$ resonance~\cite{Farrell:2026swf}. The lifetime ratio $\tau_{\Xi_b^0}/\tau_{\Xi_b^-}\simeq0.935$ accounts for most of the difference between the charged and neutral branching fractions.  While the branching fractions suffer from large hadronic uncertainties, the angular observables $\langle A_{\mathrm{FB}} \rangle$ and $\langle f_L \rangle$ provide good precision because these hadronic inputs cancel almost completely in the ratios.
In the full $[1.1,6.0]~\mathrm{GeV}^2$ bin, we obtain $\langle d\mathcal B/dq^2\rangle=(5.54^{+4.67}_{-3.30})\times10^{-8}~\mathrm{GeV}^{-2}$, which is consistent with the LQCD result~\cite{Farrell:2026swf}. The two calculations also agree within uncertainties for $\langle A_{\mathrm{FB}}\rangle$ and $\langle f_L\rangle$ in the common bins.

\begin{figure}[tbp]
	\centering
	\includegraphics[width=0.49\textwidth]{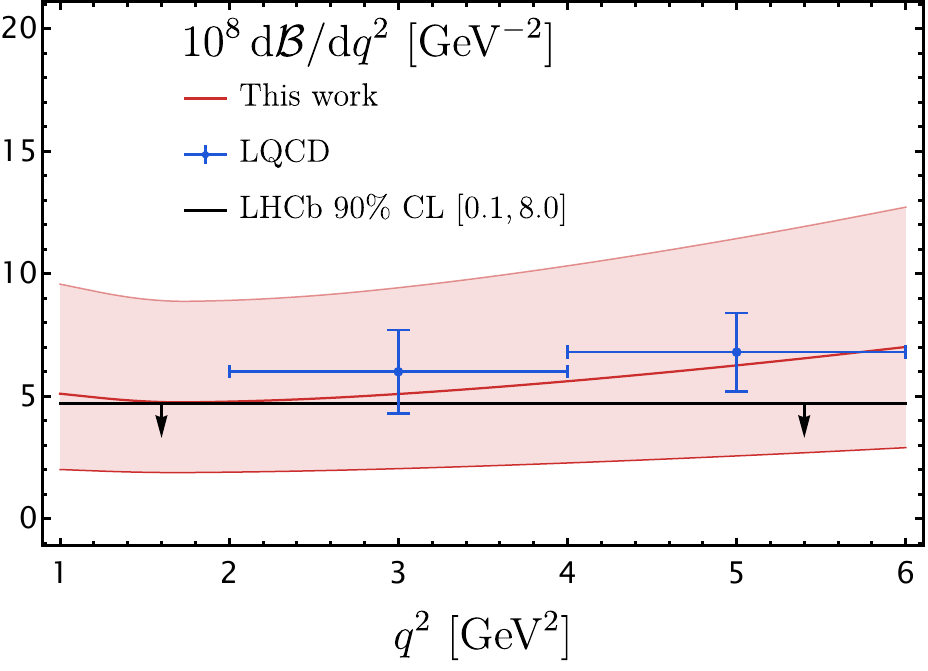}\\[6pt]
	\includegraphics[width=0.47\textwidth]{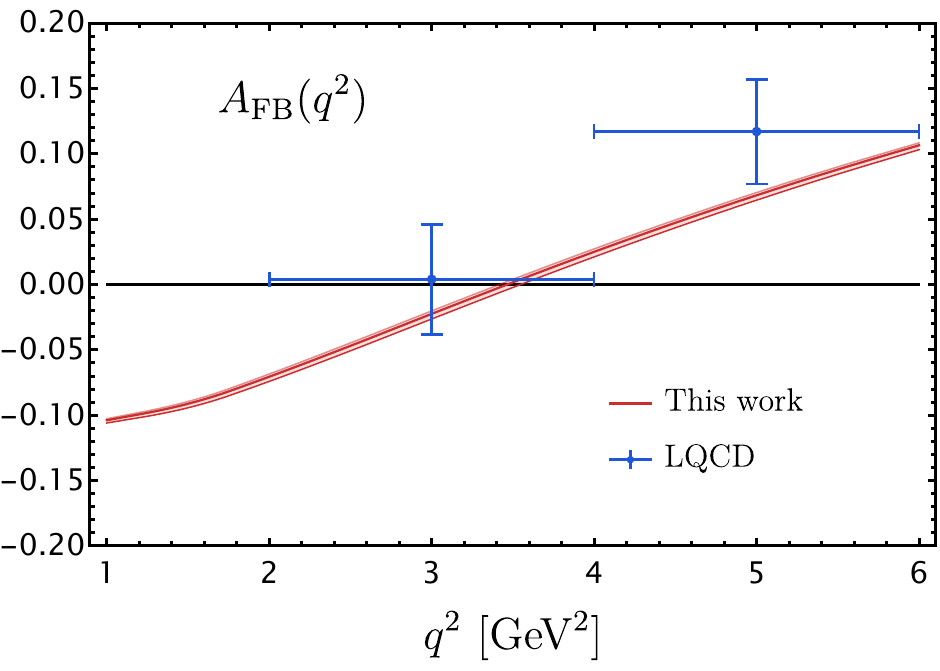}\hfill
	\includegraphics[width=0.47\textwidth]{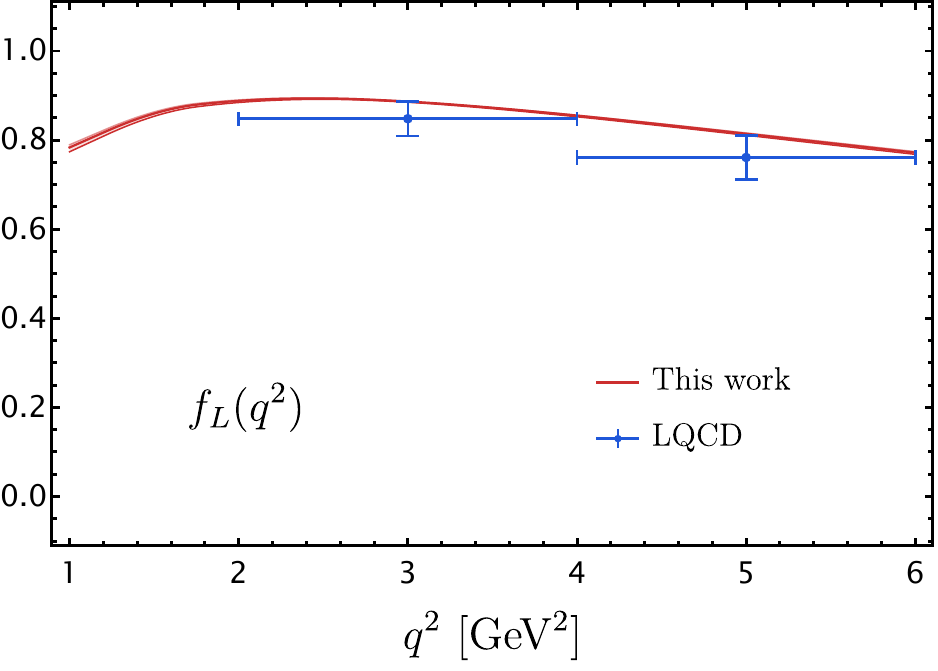}
	\caption{Predictions for $d\mathcal{B}/dq^2$ (top), $A_{\mathrm{FB}}(q^2)$ (bottom left), and $f_L(q^2)$ (bottom right) in $\Xi_b^- \to \Xi^- \mu^+ \mu^-$ (red curves with uncertainty bands), compared with LQCD results~\cite{Farrell:2026swf} (blue crosses) with the $A_{\mathrm{FB}}$ sign reversed and the LHCb $90\%$ C.L. upper limit averaged over $[0.1,8.0]~\mathrm{GeV}^2$~\cite{LHCb:2026ymd} (black line with arrows).}
	\label{fig:obs-ll}
\end{figure}

LHCb reports $\langle d\mathcal B/dq^2\rangle_{[0.1,8.0]}=(1.0\pm1.8_{\mathrm{stat}}\pm0.2_{\mathrm{syst}}\pm0.3_{\mathrm{norm}})\times10^{-8}~\mathrm{GeV}^{-2}$~\cite{LHCb:2026ymd}. The $90\%$ C.L. upper limit of $4.7\times10^{-8}~\mathrm{GeV}^{-2}$ shown in Fig.~\ref{fig:obs-ll} applies to the average over that wider bin. A direct comparison would require a measurement in the same $q^2$ interval as our prediction. 
We also plot the $q^2$ dependence of $A_{\rm FB}$ and $f_L$ in Fig.~\ref{fig:obs-ll}. $A_{\mathrm{FB}}$ changes sign within $[2.0, 4.0]~\mathrm{GeV}^2$, and we find
\begin{align}
	q_0^2(\Xi_b^- \to \Xi^- \mu^+ \mu^-) = 3.46^{+0.08}_{-0.05}~\mathrm{GeV}^2\,, \quad
	q_0^2(\Xi_b^0 \to \Xi^0 \mu^+ \mu^-) = 3.41^{+0.09}_{-0.06}~\mathrm{GeV}^2\,,
\end{align}
with the largest uncertainties coming from $\mu_h$ and the heavy-quark masses. The B-type term enters only $F_L$ and leaves the zero of $A_{\mathrm{FB}}$ at its A-type value of $3.43~\mathrm{GeV}^2$. Spectator photon emission moves the zero upward by $0.03~\mathrm{GeV}^2$ in the charged mode and downward by $0.02~\mathrm{GeV}^2$ in the neutral mode.

\subsection{Radiative decays $\Xi_b \to \Xi\, \gamma$}
\label{subsec:radiative}

Evaluating Eq.~\eqref{eq:BrGam} with  $E_\gamma = (M_{\Xi_b}^2 - m_\Xi^2)/(2M_{\Xi_b})$, we obtain the radiative branching fractions
\begin{align}
	\mathcal{B}(\Xi_b^- \to \Xi^- \gamma) &= \Bigl(2.97^{+2.23}_{-1.41}\Big|_{\omega_0}{}^{+1.39}_{-1.13}\Big|_{\mathrm{other}}\Bigr)\times 10^{-5}
	= \bigl(2.97^{+2.63}_{-1.81}\bigr)\times 10^{-5}\,, \nn
	\mathcal{B}(\Xi_b^0 \to \Xi^0 \gamma) &= \Bigl(2.94^{+2.21}_{-1.40}\Big|_{\omega_0}{}^{+1.37}_{-1.12}\Big|_{\mathrm{other}}\Bigr)\times 10^{-5}
	= \bigl(2.94^{+2.60}_{-1.79}\bigr)\times 10^{-5}\,.
\end{align}
The A-type amplitude alone gives branching fractions of $3.09\times10^{-5}$ and $2.89\times10^{-5}$ for the charged and neutral modes, respectively. Including the B-type term lowers both rates by only $0.09\%$. The C-type amplitude interferes destructively in the charged mode and constructively in the neutral mode, as expected from the opposite signs of the spectator charge sums in Eq.~\eqref{eq:lcsr-C}. This interference largely compensates for the shorter lifetime of $\Xi_b^0$. The choice of LCDA model has a larger effect on the charged branching fraction than either spectator correction. The Gaussian and free-parton models lower its central value to $1.96\times10^{-5}$ and $1.82\times10^{-5}$, respectively.

\begin{table}[tbp]
	\begin{ruledtabular}
		\begin{tabular}{lcc}
			Method / Experiment & $\mathcal{B}(\Xi_b^- \to \Xi^- \gamma)$ $(10^{-5})$ & $\mathcal{B}(\Xi_b^0 \to \Xi^0 \gamma)$ $(10^{-5})$ \\
			\hline
			This work & $2.97^{+2.63}_{-1.81}$ & $2.94^{+2.60}_{-1.79}$ \\
			LQCD~\cite{Farrell:2026swf} & $2.9 \pm 1.6$ & --- \\
			LCSR~\cite{Olamaei:2021eyo} & $1.08^{+0.63}_{-0.49}$ & $1.02^{+0.60}_{-0.46}$ \\
			LCSR~\cite{Aliev:2023mdf} & $4.8 \pm 1.3$ & --- \\
			$SU(3)_F$ symmetry~\cite{Wang:2020wxn} & $1.23 \pm 0.64$ & $1.16 \pm 0.60$ \\
			Quark model~\cite{Geng:2022xpn} & $1.1 \pm 0.1$ & $1.0 \pm 0.1$ \\
			Quark model~\cite{Davydov:2022glx} & $0.95 \pm 0.15$ & --- \\
			LHCb ($95\%$ C.L.)~\cite{LHCb:2021hfz} & $< 13$ & --- \\
		\end{tabular}
	\end{ruledtabular}
	\caption{Predictions for $\mathcal{B}(\Xi_b^{-,0} \to \Xi^{-,0} \gamma)$ (in units of $10^{-5}$) compared with LQCD, other theoretical calculations, and the LHCb $95\%$ C.L. bound.}
	\label{tab:rad}
\end{table}
As summarized in Table~\ref{tab:rad}, our prediction for the charged mode lies below the LHCb upper limit~\cite{LHCb:2021hfz} and is close to the LQCD result~\cite{Farrell:2026swf}. The uncertainty from $\omega_0$ alone covers much of the spread among the other theoretical predictions.

\section{Conclusion}
\label{sec:conclusion}

We have studied the rare decays $\Xi_b\to\Xi\ell^+\ell^-$ and $\Xi_b\to\Xi\gamma$ at large recoil using SCET light-cone sum rules. The structure of the Ioffe-type $\Xi$ interpolating current determines both the A- and B-type projections. Through one loop, the leading A-type sum rule depends on $\phi_3^{+-}(\omega_1,\omega_2)+\phi_3^{-+}(\omega_2,\omega_1)$, so any flavor-antisymmetric difference in the $\Xi_b$ LCDAs cancels identically. The B-type sum rule receives a nonvanishing twist-two contribution from the extra contraction of the two strange quarks. The C-type sum rule depends on the two-light-cone $\Xi_b$ soft functions weighted by the spectator electric charges.

In the exponential model we find $\xi_\Xi^{\mathrm{NLO}}(0)=0.248^{+0.097}_{-0.085}$. The one-loop correction at maximum recoil is below $2\%$ in all three LCDA models, whereas changing the shape at fixed inverse moment shifts the central value by up to $22\%$. Still, the uncertainty in $\omega_0$ dominates the error on the absolute rates. A determination of the $\Xi_b$ LCDAs independent of $\Lambda_b$ inputs would therefore help reduce this uncertainty.

In $\Xi_b^-\to\Xi^-\mu^+\mu^-$ the B- and C-type terms together change the rate integrated over $1.1\leq q^2\leq6.0~\mathrm{GeV}^2$ by less than $1\%$. The B-type term changes the longitudinal rate without moving the zero crossing of $A_{\mathrm{FB}}$. Spectator photon emission splits the charged and neutral zero crossings by about $0.05~\mathrm{GeV}^2$. In the radiative modes, interference with the spectator amplitude lowers the charged rate by $3.6\%$ and raises the neutral rate by $1.8\%$. These shifts largely offset the lifetime difference, giving nearly equal radiative branching fractions. A measurement of both modes would test this cancellation.

\section*{Acknowledgments}
This work was supported in part by the National Natural Science Foundation of China under Grant No. 12105112.

\appendix

\section{$\Xi_b$-baryon LCDAs and one-loop scale dependence}
\label{appendix-A}

The nonlocal three-quark matrix element defining the $\Xi_b$-baryon LCDAs in HQET is parametrized in coordinate space as~\cite{Feldmann:2011xf,Bell:2013tfa}
\begin{align}
	&\quad \epsilon^{abc}\langle 0 | q_{1,\alpha}^a(z_1) s_\beta^b(z_2) h_v^c(0) | \Xi_b(v, s) \rangle \nn
	& \equiv \frac{1}{4}\Bigl\{
	f_{\Xi_b}^{(1)}\bigl[\tilde{M}^{(1)}(v, z_1, z_2)\gamma_5 C^T\bigr]_{\beta\alpha}
	+ f_{\Xi_b}^{(2)}\bigl[\tilde{M}^{(2)}(v, z_1, z_2)\gamma_5 C^T\bigr]_{\beta\alpha}
	\Bigr\} u_{\Xi_b}(v, s)\,,
\end{align}
where $q_1 = d$ for $\Xi_b^-$ and $q_1 = u$ for $\Xi_b^0$. When the first-order transverse-derivative terms required for the $D$-dimensional one-loop matching in Sec.~\ref{subsec:lcsr-A} are retained, the momentum-space projectors for spectator fields separated along the $\bar{n}$ light cone read
\begin{align}
	&\quad M^{(1)}(\omega_1, \omega_2) \nn
	&= \frac{\slashed{\bar{n}}\slashed{n}}{8}\,\phi_3^{+-}(\omega_1,\omega_2)
	+ \frac{\slashed{n}\slashed{\bar{n}}}{8}\,\phi_3^{-+}(\omega_1,\omega_2) \nn
	&\quad - \frac{1}{D-2}\int_0^{\omega_1} d\omega_1'\,\phi_3^{(i)}(\omega_1',\omega_2)\slashed{v}\gamma_\mu^\perp\frac{\partial}{\partial k_{1\mu}^\perp}
	- \frac{1}{D-2}\int_0^{\omega_2} d\omega_2'\,\phi_3^{(ii)}(\omega_1,\omega_2')\gamma_\mu^\perp\slashed{v}\frac{\partial}{\partial k_{2\mu}^\perp} \nn
	&\quad - \frac{1}{D-2}\int_0^{\omega_1} d\omega_1'\,\phi_Y(\omega_1',\omega_2)\slashed{\bar{n}}\gamma_\mu^\perp\frac{\partial}{\partial k_{1\mu}^\perp}
	- \frac{1}{D-2}\int_0^{\omega_2} d\omega_2'\,\phi_Y(\omega_1,\omega_2')\gamma_\mu^\perp\slashed{\bar{n}}\frac{\partial}{\partial k_{2\mu}^\perp}\,,
	\label{eq:M1-proj}
\end{align}
and
\begin{align}
	M^{(2)}(\omega_1, \omega_2)
	&= \frac{\slashed{n}}{2}\,\phi_2(\omega_1,\omega_2) + \frac{\slashed{\bar{n}}}{2}\,\phi_4(\omega_1,\omega_2) \nn
	&\quad - \frac{1}{D-2}\gamma_\mu^\perp\int_0^{\omega_1} d\omega_1'\Bigl[\bigl(\phi_{42}^{(i)} - \phi_X\bigr)\frac{\slashed{n}\slashed{\bar{n}}}{4}
	+ \bigl(\phi_{42}^{(i)} + \phi_X\bigr)\frac{\slashed{\bar{n}}\slashed{n}}{4}\Bigr](\omega_1',\omega_2)\frac{\partial}{\partial k_{1\mu}^\perp} \nn
	&\quad - \frac{1}{D-2}\gamma_\mu^\perp\int_0^{\omega_2} d\omega_2'\Bigl[\bigl(\phi_{42}^{(ii)} - \phi_X\bigr)\frac{\slashed{\bar{n}}\slashed{n}}{4}
	+ \bigl(\phi_{42}^{(ii)} + \phi_X\bigr)\frac{\slashed{n}\slashed{\bar{n}}}{4}\Bigr](\omega_1,\omega_2')\frac{\partial}{\partial k_{2\mu}^\perp}\,,
	\label{eq:M2-proj}
\end{align}
where $\partial/\partial k_{j\mu}^\perp$ acts on the partonic amplitude prior to setting $k_{j\perp}\to 0$. In the WW approximation, the twist-three off-light-cone distributions entering the one-loop matching satisfy
\begin{align}
	\int_0^{\omega_1} d\omega_1'\,\phi_3^{(i)}(\omega_1',\omega_2) = \frac{1}{2}\omega_1\,\phi_3^{-+}(\omega_1,\omega_2)\,, \quad
	\int_0^{\omega_2} d\omega_2'\,\phi_3^{(ii)}(\omega_1,\omega_2') = \frac{1}{2}\omega_2\,\phi_3^{+-}(\omega_1,\omega_2)\,.
	\label{eq:WW-rel}
\end{align}

For the nonfactorizable C-type correlation function~\eqref{eq:PiC-def}, the spectator quarks are separated along opposite light cones. In terms of $\omega_j = \bar{n}\cdot k_j$ and $\bar{\omega}_j = n\cdot k_j$, the corresponding two-light-cone soft projectors take the form~\cite{Feldmann:2023plv,Lu:2025gjt}
\begin{align}
	M^{(1)}(\omega_1, \bar{\omega}_2)
	&= \frac{\slashed{\bar{n}}\slashed{n}}{4}\bigl[\chi_3^{(0)}(\omega_1,\bar{\omega}_2) - \chi_Y(\omega_1,\bar{\omega}_2)\bigr] \nn
	&\quad + \frac{\slashed{n}\slashed{\bar{n}}}{4}\bigl[\chi_3^{(0)}(\omega_1,\bar{\omega}_2) + \chi_Y(\omega_1,\bar{\omega}_2) + \chi_3^{(i)}(\omega_1,\bar{\omega}_2) + \chi_3^{(ii)}(\omega_1,\bar{\omega}_2)\bigr] + \mathcal{O}(\partial_\perp)\,, \nn
	M^{(2)}(\omega_1, \bar{\omega}_2)
	&= \frac{\slashed{\bar{n}}}{2}\bigl[\chi_2(\omega_1,\bar{\omega}_2) + \chi_{42}^{(i)}(\omega_1,\bar{\omega}_2)\bigr]
	+ \frac{\slashed{n}}{2}\bigl[\chi_2(\omega_1,\bar{\omega}_2) + \chi_{42}^{(ii)}(\omega_1,\bar{\omega}_2)\bigr] + \mathcal{O}(\partial_\perp)\,,
\end{align}
with $M^{(1,2)}(\bar{\omega}_1,\omega_2) = M^{(1,2)}(\omega_1,\bar{\omega}_2)|_{n \leftrightarrow \bar{n},\,\omega_1\to\bar{\omega}_1,\,\bar{\omega}_2\to\omega_2}$.

In our default exponential model with scale parameter $\omega_0$, the LCDAs and soft function entering the A-, B-, and C-type sum rules read
\begin{align}
	\phi_3^{+-}(\omega_1,\omega_2) &=\phi_3^{-+}(\omega_2,\omega_1)= \frac{2\omega_1}{\omega_0^3}\,e^{-(\omega_1+\omega_2)/\omega_0}\,,  \nn
	\phi_2(\omega_1,\omega_2) &= \frac{\omega_1\omega_2}{\omega_0^4}\,e^{-(\omega_1+\omega_2)/\omega_0}\,, \nn
	\chi_3^{(0)}(\bar{\omega}_1,\omega_2) - \chi_Y(\bar{\omega}_1,\omega_2) &= \frac{\bar{\omega}_1\omega_2}{\omega_0^4}\,e^{-(\bar{\omega}_1+\omega_2)/\omega_0}\,\theta(\bar{\omega}_1)\theta(\omega_2)\,.
	\label{eq:exp-model}
\end{align}
These models include $SU(3)_F$ breaking through $\omega_0$ while keeping the flavor-symmetric WW form. However, any flavor-antisymmetric momentum-sharing difference between $q_1$ and $s$ cancels identically in the A-type sum rule through NLO, since Eqs.~\eqref{eq:PiA-OPE} and~\eqref{eq:phi3eff} depend only on $\phi_3^{+-}(\omega_1,\omega_2) + \phi_3^{-+}(\omega_2,\omega_1)$.

Finally, to verify the one-loop factorization-scale independence~\eqref{eq:scale-check} in Sec.~\ref{subsec:lcsr-A}, we record the momentum-space scale derivatives of the tree-level LCSR convolutions. In terms of the coordinate-space distribution $\Phi_3^{+-}(\tau_1,\tau_2) = \int_0^\infty d\omega_1 d\omega_2\, e^{-i(\omega_1 \tau_1 + \omega_2 \tau_2)}\phi_3^{+-}(\omega_1,\omega_2)$, the convolution with the tree-level jet kernel can be written as
\begin{align}
	\int_0^\infty d\omega_1 d\omega_2\,\frac{\phi_3^{+-}(\omega_1,\omega_2)}{\omega - \bar{n}\cdot p - i0}
	= i\int_0^\infty d\tau\, e^{i(\bar{n}\cdot p + i0)\tau}\,\Phi_3^{+-}(\tau,\tau)\,.
	\label{eq:rge-transform}
\end{align}
Setting $\tau_1 = \tau_2 = \tau$ in the coordinate-space one-loop RG equation for the nonlocal matrix element $f_{\Xi_b}^{(1)}(\mu)\,\Phi_3^{+-}(\tau_1,\tau_2,\mu)$~\cite{Knodlseder:2011gc} and integrating over $\tau$ via Eq.~\eqref{eq:rge-transform} directly yields
\begin{align}
	&\quad\frac{d}{d\ln\mu}\int_0^\infty d\omega_1 d\omega_2\,\frac{f_{\Xi_b}^{(1)}\phi_3^{+-}(\omega_1,\omega_2)}{\omega - \bar{n}\cdot p}\nn
	&= a_s\int_0^\infty d\omega_1 d\omega_2\,\frac{f_{\Xi_b}^{(1)}\phi_3^{+-}(\omega_1,\omega_2)}{\omega - \bar{n}\cdot p} 
	\left[-4\ln\frac{\mu}{\omega - \bar{n}\cdot p} + 8 - 2\ln\eta_1 - \frac{2\eta_2}{\eta_2 - 1}\ln\eta_2\right]\,,
	\label{eq:rge-phi3-mom}
\end{align}
with the $\phi_3^{-+}$ equation obtained by $\eta_1 \leftrightarrow \eta_2$. Analogously, combining the one-loop evolution of $\phi_2(\omega_1,\omega_2)$ with $d\ln f_{\Xi_b}^{(2)}/d\ln\mu = 3a_s$~\cite{Ball:2008fw} gives
\begin{align}
	&\quad\frac{d}{d\ln\mu}\int_0^\infty d\omega_1 d\omega_2\,\frac{f_{\Xi_b}^{(2)}\phi_2(\omega_1,\omega_2)}{\omega - \bar{n}\cdot p} \nn
	&= a_s\int_0^\infty d\omega_1 d\omega_2\,\frac{f_{\Xi_b}^{(2)}\phi_2(\omega_1,\omega_2)}{\omega - \bar{n}\cdot p} 
	\left[-4\ln\frac{\mu}{\omega - \bar{n}\cdot p} + 5 - \frac{2\eta_1}{\eta_1 - 1}\ln\eta_1 - \frac{2\eta_2}{\eta_2 - 1}\ln\eta_2\right]\,.
	\label{eq:rge-phi2-mom}
\end{align}

\end{document}